\documentclass[10pt]{article}
\usepackage[margin=1in]{geometry}
\usepackage[T1]{fontenc}
\usepackage{newtxtext,newtxmath}
\usepackage{microtype}
\usepackage{graphicx}
\usepackage{booktabs}
\usepackage{multirow}
\usepackage{longtable}
\usepackage{array}
\usepackage[table]{xcolor}
\usepackage{enumitem}
\usepackage{caption}
\usepackage[numbers,sort&compress]{natbib}
\usepackage[hidelinks]{hyperref}
\usepackage[capitalise,noabbrev]{cleveref}
\usepackage{xspace}
\usepackage{adjustbox}
\usepackage{xurl}
\usepackage[section]{placeins}

\graphicspath{{figures/}}

\newif\ifhaveablation\haveablationtrue
\newif\ifhavelongctx\havelongctxtrue
\newif\ifhaveneedle\haveneedletrue
\newif\ifhaveaccuracy\haveaccuracytrue
\newif\ifhaveeffort\haveeffortfalse
\newif\ifhavellamanomtp\havellamanomtptrue
\newif\ifhavetschat\havetschattrue

\newcommand{\ablKvBfLongSixtyFourDelta}{+1}

\newcommand{\ablKvBfMidOneDelta}{+2}

\newcommand{\ablKvFpLongSixtyFourDelta}{+5}

\newcommand{\ablKvFpMidOneDelta}{+1}

\newcommand{\ablMtpOneChatOneDelta}{-6}

\newcommand{\ablMtpOneMidSixtyFourDelta}{+11}

\newcommand{\ablMtpTwoChatOneDelta}{+0}

\newcommand{\ablMtpTwoChatSixtyFourDelta}{+1}

\newcommand{\ablMtpTwoMidOneDelta}{+6}

\newcommand{\ablMtpTwoMidSixtyFourDelta}{+5}

\newcommand{\ablPrefixOnChatSixtyFourDelta}{-1}

\newcommand{\ablPrefixOnMidSixtyFourDelta}{+1}

\newcommand{\accSglangChat}{2.11}

\newcommand{\accSglangMid}{1.75}

\newcommand{\accVllmChat}{2.36}

\newcommand{\accVllmMid}{1.88}

\newcommand{\capConcMtp}{73.5}
\newcommand{\capConcNomtp}{138.0}

\newcommand{\capFracMinSixtyFour}{90}
\newcommand{\capMaxLen}{40,960}
\newcommand{\capPoolKvBfM}{1.41}
\newcommand{\capPoolKvFpM}{2.11}

\newcommand{\capPoolLongNvM}{5.80}
\newcommand{\capPoolMtpM}{3.01}
\newcommand{\capPoolNomtpM}{5.65}
\newcommand{\capRatioNvBf}{2.1}

\newcommand{\chatInMedian}{29}

\newcommand{\chatOutMedian}{290}
\newcommand{\ckptGBBf}{113.6}
\newcommand{\ckptGBFp}{60.2}

\newcommand{\gdnStateMiBFp}{60}

\newcommand{\gpuResidentGBFp}{39.7}
\newcommand{\idlePowerMedian}{113}

\newcommand{\kfMtpDecodeOne}{270}

\newcommand{\kfMtpPeakTok}{2,595}
\newcommand{\kfMtpUsdNvl}{0.34}
\newcommand{\kfMtpWh}{41}
\newcommand{\kfNomtpDecodeOne}{222}

\newcommand{\kfNomtpPeakTok}{3,049}
\newcommand{\kfNomtpUsdNvl}{0.29}
\newcommand{\kfNomtpWh}{36}
\newcommand{\kfTtftAEightk}{228}
\newcommand{\kfTtftAThirtytwok}{998}
\newcommand{\kibPerTokMtp}{17.4}
\newcommand{\kibPerTokNomtp}{9.6}
\newcommand{\kvGiBPerMBf}{20.3}

\newcommand{\kvGiBPerMNv}{5.9}
\newcommand{\lcNvPrefillGapMax}{9}
\newcommand{\lcNvPrefillGapMin}{5}
\newcommand{\lcPrefillBfMax}{30.6}
\newcommand{\lcPrefillBfShort}{36.0}
\newcommand{\lcPrefillFpMax}{32.2}
\newcommand{\lcPrefillFpShort}{36.6}
\newcommand{\lcPrefillNvMax}{29.2}
\newcommand{\lcPrefillNvShort}{34.8}
\newcommand{\lcTpotMaxAll}{4.1}
\newcommand{\lcTpotMinAll}{3.2}
\newcommand{\lcTpotNvFourMax}{56.5}
\newcommand{\lcTputNvFourMax}{27}
\newcommand{\lcTputNvOneMax}{26}
\newcommand{\lcTtftFpMax}{8.1}
\newcommand{\lcTtftNvFourMax}{23.0}
\newcommand{\lcTtftNvMax}{9.0}
\newcommand{\maxRunSglangMtp}{48}
\newcommand{\maxRunSglangNomtp}{547}
\newcommand{\maxRunTsMtp}{80}
\newcommand{\maxRunTsNomtp}{160}

\newcommand{\mtpGainLlamaMaxOne}{+11}
\newcommand{\mtpGainLlamaMaxSixtyFour}{-44}

\newcommand{\mtpGainLlamaMidSixtyFour}{-45}
\newcommand{\mtpGainLlamaMinOne}{-13}
\newcommand{\mtpGainLlamaMinSixtyFour}{-63}

\newcommand{\mtpGainMaxOneGpu}{88}

\newcommand{\mtpGainMinOneGpu}{15}

\newcommand{\mtpGainSglangChatSixtyFour}{+46}

\newcommand{\mtpGainSglangMidOne}{+47}

\newcommand{\mtpGainTsChatSixtyFour}{+19}

\newcommand{\mtpGainTsMidOne}{+50}
\newcommand{\mtpGainTsMidSixtyFour}{-11}

\newcommand{\mtpGainVllmChatSixtyFour}{+23}

\newcommand{\mtpGainVllmMidOne}{+22}
\newcommand{\mtpGainVllmMidSixtyFour}{-15}

\newcommand{\mtpTwoVsThreeCells}{9}
\newcommand{\mtpTwoVsThreeMax}{6}
\newcommand{\mtpTwoVsThreeMin}{0}
\newcommand{\needleMinItems}{27}
\newcommand{\needleMinScore}{1.00}
\newcommand{\ngramTableGBBf}{41.0}
\newcommand{\ngramTableGBFp}{20.5}
\newcommand{\poolGiBSglangMtp}{27.8}

\newcommand{\poolGiBTsMtp}{41.8}

\newcommand{\poolGiBVllmMtp}{49.9}

\newcommand{\poolTokLlamaMtp}{0.26}

\newcommand{\poolTokSglangMtp}{1.26}

\newcommand{\powMeanLlamaMaxSixtyFour}{257}
\newcommand{\powMeanMaxOne}{360}
\newcommand{\powMeanMinOne}{202}
\newcommand{\powMeanMinSixtyFour}{359}
\newcommand{\prefixGainSixteen}{2.0}
\newcommand{\prefixGainSixtyFour}{2.5}

\newcommand{\prefixOffTputSixteen}{659}
\newcommand{\prefixOffTputSixtyFour}{800}
\newcommand{\prefixOffTtftOne}{261}

\newcommand{\prefixOffTtftSixtyFour}{1,265}

\newcommand{\prefixOnTputSixteen}{1,287}
\newcommand{\prefixOnTputSixtyFour}{1,987}
\newcommand{\prefixOnTtftOne}{87}

\newcommand{\prefixOnTtftSixtyFour}{370}

\newcommand{\probeSglangThirtytwok}{38}

\newcommand{\probeVllmThirtytwok}{12}
\newcommand{\qsaKvBf}{20,480}

\newcommand{\startupMaxTsMin}{20.5}

\newcommand{\startupMedianLlamaS}{21}

\newcommand{\startupMedianVllmS}{90}

\newcommand{\tpotLlamaMidSixtyFour}{208.64}

\newcommand{\tpotVllmChatOne}{2.67}

\newcommand{\tputLlamaMidOne}{128}
\newcommand{\tputLlamaMidSixtyFour}{286}

\newcommand{\tputLlamaNoMtpMidOne}{128}
\newcommand{\tputLlamaNoMtpMidSixtyFour}{517}

\newcommand{\tputSglangChatOne}{270}

\newcommand{\tputSglangMidOne}{219}
\newcommand{\tputSglangMidSixtyFour}{2,019}

\newcommand{\tputSglangXlSixtyFour}{395}

\newcommand{\tputTsMidOne}{174}

\newcommand{\tputTsNoMtpMidSixtyFour}{2,457}

\newcommand{\tputTsXlSixtyFour}{384}
\newcommand{\tputVllmChatOne}{355}
\newcommand{\tputVllmChatSixtyFour}{4,050}

\newcommand{\tputVllmMidOne}{270}

\newcommand{\tputVllmNoMtpLongSixtyFour}{1,446}

\newcommand{\tputVllmNoMtpMidSixtyFour}{3,049}

\newcommand{\tputVllmXlSixtyFour}{447}

\newcommand{\ttftLlamaLongOne}{1,751}

\newcommand{\ttftSglangChatSixtyFour}{1,790}
\newcommand{\ttftSglangLongOne}{254}

\newcommand{\ttftSglangNoMtpChatSixtyFour}{103}

\newcommand{\ttftSglangNoMtpXlSixtyFour}{58,860}

\newcommand{\ttftSglangXlSixtyFour}{37,330}

\newcommand{\ttftTsLongOne}{289}
\newcommand{\ttftTsLongSixtyFour}{631}

\newcommand{\ttftTsNoMtpLongSixtyFour}{9,165}

\newcommand{\ttftTsXlSixtyFour}{2,418}
\newcommand{\ttftVllmChatOne}{31}
\newcommand{\ttftVllmChatSixtyFour}{111}
\newcommand{\ttftVllmLongOne}{228}

\newcommand{\ttftVllmXlSixtyFour}{5,010}

\newcommand{\usdLlamaNoMtpMidSixtyFour}{1.72}
\newcommand{\usdSglangMidSixtyFour}{0.44}

\newcommand{\usdTsNoMtpMidSixtyFour}{0.36}
\newcommand{\usdVllmMidSixtyFour}{0.34}
\newcommand{\usdVllmNoMtpMidSixtyFour}{0.29}

\newcommand{\whmLlamaMidSixtyFour}{224}

\newcommand{\whmSglangChatOne}{287}
\newcommand{\whmSglangChatSixtyFour}{39}

\newcommand{\whmVllmChatOne}{269}
\newcommand{\whmVllmChatSixtyFour}{27}

\newcommand{\whmVllmNoMtpChatOne}{338}

\newcommand{\whmVllmNoMtpMidSixtyFour}{36}

\newcommand{\repourl}{https://github.com/divakar-yadav/qwen4-h100-serving}
\newcommand{\codeavail}{\ifx\repourl\empty available from the authors on request\else available at \url{\repourl}\fi}

\title{Qwen4-35B-A3B on One H100: A Deployment-Centric Analysis of a Hybrid Linear/Sparse-Attention Mixture-of-Experts Model}
\author{Divakar Kumar Yadav\\University of Wisconsin--Milwaukee \and Deepak Kumar\\Illinois Institute of Technology, Chicago \and Tian Zhao\\University of Wisconsin--Milwaukee}
\date{}

\begin{document}
\maketitle

\begin{abstract}
Qwen4-35B-A3B combines Gated DeltaNet linear attention, sparse attention, a 256-expert mixture of
experts, a \ngramTableGBFp\,GB n-gram embedding table and a built-in multi-token-prediction (MTP) head. We
measure what this design means for serving the model on one NVIDIA H100 NVL. We compare vLLM, SGLang,
TokenSpeed and llama.cpp, each with MTP on and off, on fixed-length and conversational workloads at
concurrency 1--64 with three repeats per cell, ablate the vLLM configuration one setting at a time, sweep
the prompt length up to 256K tokens, and record memory, GPU power and energy. With the n-gram table in host memory the GPU holds
\gpuResidentGBFp\,GB of weights; whether memory or an engine's admission limit bounds concurrency depends on
the engine and the prompt length. vLLM with MTP is the fastest engine for a single user
(\tputVllmChatOne{} output tokens/s on conversational prompts) and reaches \tputVllmChatSixtyFour{} tokens/s
at 64 concurrent requests. MTP raises single-user speed by \mtpGainMinOneGpu--\mtpGainMaxOneGpu\% on vLLM,
SGLang and TokenSpeed but not on llama.cpp, and under load it helps on the conversational workload while
lowering throughput on the fixed-length one; the recipe's default of three draft tokens was not faster than
two in any cell we measured. KV-cache precision (NVFP4, FP8 or BF16) changes vLLM decode throughput by only a
few percent, but NVFP4 prefill is \lcNvPrefillGapMin--\lcNvPrefillGapMax\% slower than FP8, and the NVFP4 pool
holds \capRatioNvBf{} times as many tokens as BF16. Prefix caching raises throughput \prefixGainSixtyFour-fold
on a shared-prefix workload at 64 concurrent requests, and single-request decode speed stays flat up to
256K-token prompts. At high concurrency the GPU sits at its 400\,W power cap, and energy falls to
\whmVllmChatSixtyFour\,Wh per million output tokens. Every number is regenerated from logged runs by scripts that, with the harness and raw logs, are
\codeavail.
\end{abstract}

\section{Introduction}
\label{sec:intro}

Qwen4-35B-A3B was released on 2026-12-03~\cite{qwen2026modelcard}. It is a 35B-parameter
mixture-of-experts model with 3B active parameters, and it departs from the standard decoder in three
ways that matter for deployment. Three quarters of its layers are Gated DeltaNet linear-attention layers
that keep a fixed-size recurrent state instead of a KV cache. The remaining quarter use a sparse
attention mechanism (QSA) whose KV cache is small per token. A 20B-parameter n-gram embedding table,
a third of the checkpoint, is read for only 16 rows per token. Finally, a built-in multi-token-prediction
head serves as a speculative drafter. Inference engines added support within days. The vendor
and launch posts report throughput on B300, GB200 and H200~\cite{vllm2026qwen4blog,hf2026qwen4blog}, and
community posts report it on other accelerators~\cite{gpustack2026ppu,kr4ckhe4d2026amd}.

A team that wants to serve this model on a single H100, a common datacenter GPU, has to make several
decisions that none of these posts answers for that hardware:
\begin{itemize}[leftmargin=*,nosep]
  \item \emph{Does it fit, and for how many users?} With the n-gram table offloaded to host memory, the
        weights the GPU holds are small. Concurrency is then limited by a mix of per-sequence recurrent state
        and per-token KV, and by each engine's admission policy.
  \item \emph{Which engine?} vLLM, SGLang, TokenSpeed and llama.cpp each ship a different Qwen4 recipe,
        with different KV dtypes, speculative-decoding depth, state precision and concurrency limits.
  \item \emph{Does the built-in MTP drafter pay off,} for one user and under load?
  \item \emph{What do power, energy and cost per token look like} on a power-capped H100 NVL?
\end{itemize}

This paper answers these questions with measurements on one H100 NVL. We run a resumable harness over
four engines, with speculative decoding on and off, on four fixed-length workloads and one conversational
workload at concurrency 1--64, with three repeats per cell, ablate the vLLM configuration one setting at a
time, sweep the prompt length up to 256K tokens, and record engine-reported memory, GPU power and energy throughout. Every number in the paper is generated from logged runs or is
cited from a published source. The runs, the harness, the engine logs and the exact server command lines
are \codeavail.

\paragraph{Contributions.}
\begin{itemize}[leftmargin=*,nosep]
  \item A memory model of Qwen4-35B-A3B from its checkpoint and configuration: \gpuResidentGBFp\,GB of
        GPU-resident FP8 weights, a \ngramTableGBFp\,GB host-resident n-gram table, \kvGiBPerMNv\,KiB of
        NVFP4 KV per token and a fixed \gdnStateMiBFp\,MiB FP32 recurrent state per sequence, compared with
        each engine's own pool accounting (Sections~\ref{sec:res:keyfacts} and~\ref{sec:res:capacity}).
  \item To our knowledge, as of 2026-12-09, the first published measurement of four engines serving this
        model on an H100, with MTP on and off (Section~\ref{sec:res:engines}). vLLM with MTP is fastest for a
        single user (\tputVllmChatOne{} tokens/s on conversational prompts), and vLLM leads under load (up to
        \tputVllmChatSixtyFour{} tokens/s at 64 concurrent chat requests).
  \item A measurement of when MTP pays off (Sections~\ref{sec:res:mtp} and~\ref{sec:res:ablation}): it raises
        single-user speed by \mtpGainMinOneGpu--\mtpGainMaxOneGpu\% on three engines but not on llama.cpp,
        and under load its effect depends on the workload and the draft depth. Two draft tokens match or
        exceed the recipe's default of three in every cell we measured.
  \item vLLM ablations on Hopper (Section~\ref{sec:res:ablation}): NVFP4, FP8 and BF16 KV caches give nearly
        the same decode throughput, so KV precision is mainly a capacity choice (the NVFP4 pool holds
        \capRatioNvBf{} times the tokens of BF16); the n-gram table can stay in host memory at no measurable
        cost; and prefix caching raises throughput \prefixGainSixtyFour-fold on a shared-prefix workload at 64
        concurrent requests.
  \item A long-context sweep on vLLM up to 256K-token prompts (Section~\ref{sec:res:longctx}):
        single-request decode speed stays flat with prompt length, prefill runs at about
        \lcPrefillNvMax--\lcPrefillFpShort\,K tokens/s, and NVFP4 prefill is
        \lcNvPrefillGapMin--\lcNvPrefillGapMax\% slower than FP8.
  \item Power and energy findings (Section~\ref{sec:res:energy}): the GPU runs at its 400\,W cap under load,
        and energy falls from \whmVllmChatOne{} to \whmVllmChatSixtyFour\,Wh per million output tokens between
        1 and 64 concurrent requests.
  \item A decision table for practitioners (Table~\ref{tab:decision}) and a resumable harness in which every
        number in the paper is regenerated from raw logs.
\end{itemize}

\section{Background}
\label{sec:background}

\paragraph{Qwen4-35B-A3B.}
Qwen4-35B-A3B was released on 2026-12-03 under Apache-2.0~\cite{qwen2026modelcard}. Its model card
describes it as a causal language model with a vision encoder and ``35B with 3B activated, plus 20B
n-gram embedding and 2B MTP'' parameters. The 40 decoder layers follow the pattern
$10\times\big(3\times(\text{Gated DeltaNet}\rightarrow\text{MoE})\rightarrow 1\times(\text{QSA}\rightarrow\text{MoE})\big)$,
with hidden size 2048 and a 248{,}320-entry vocabulary. Each MoE layer has 256 experts (expert
dimension 512), of which 8 routed experts and 1 shared expert are active per token. The architecture
continues the Qwen3.8-Next design~\cite{qiu2026qwen38next}: token mixing is a 3:1 hybrid of Gated
DeltaNet (GDN)~\cite{yang2024gdn} linear attention and Qwen Sparse Attention (QSA), and a large n-gram
embedding table sits outside the backbone.
\begin{itemize}[leftmargin=*,nosep]
  \item \textbf{GDN layers} (30 of 40) keep a fixed-size recurrent state per sequence instead of a KV
        cache: 32 value heads and 16 query/key heads of dimension 128. In FP32, which is the
        \texttt{mamba\_ssm\_dtype} in the checkpoint's \texttt{config.json}, the state is
        $30\times32\times128\times128\times4$\,B $=\gdnStateMiBFp$\,MiB per sequence, plus a small
        convolution state (Table~\ref{tab:keyfacts}).
  \item \textbf{QSA layers} (10 of 40) are the only layers with a KV cache: 16 query heads and 2 KV
        heads of dimension 256, i.e.\ $10\times2\times2\times256=10{,}240$ cached values per token
        (\qsaKvBf\,B/token in BF16). A lightweight indexer (MQA, 4 query heads, one shared 128-d key,
        keys averaged over blocks of 4 tokens) selects up to 512 blocks (2{,}048 tokens) of context per
        query~\cite{qwen2026modelcard,qiu2026qwen38next}.
  \item \textbf{N-gram (``Engram'') embedding.} One table of 10M bigram/trigram rows is read at layer 2.
        In the FP8 checkpoint it occupies \ngramTableGBFp\,GB of the \ckptGBFp\,GB on disk (BF16:
        \ngramTableGBBf\,GB of \ckptGBBf\,GB; our header-level accounting in
        Section~\ref{sec:res:keyfacts}). Each token reads only 16 rows, so the table can stay in
        host memory with rows gathered over PCIe. vLLM does this by default (pinned host
        memory~\cite{vllm2026qwen4blog}), and the GGUF instructions place the table on the CPU
        explicitly~\cite{unsloth2026gguf}. Section~\ref{sec:method} records the placement each engine
        used.
  \item \textbf{Multi-token prediction (MTP).} A one-layer MTP module (updated on 2026-12-07; main
        weights unchanged) serves as the drafter for self-speculative decoding~\cite{leviathan2023spec,gloeckle2024mtp,deepseek2024v3}.
\end{itemize}
The model card states a native context length of 1{,}048{,}576 tokens. The model is post-trained for
an NVFP4 KV cache~\cite{vllm2026qwen4blog}. Thinking has four levels,
\texttt{reasoning\_effort} $\in\{$xhigh, high (default), low, off$\}$, passed through the chat
template~\cite{qwen2026modelcard}.

\paragraph{Why deployment is unusual.}
Three properties make single-GPU deployment of this model different from a standard MoE transformer.
(i) The weights the GPU actually reads per step are much smaller than the checkpoint: \ngramTableGBFp\,GB of the
FP8 checkpoint is a host-resident table. (ii) Per-sequence memory has two parts. One is a constant
GDN state (tens of MiB regardless of length). The other is a KV cache in only 10 layers that grows
with length but is small per token. Short-context concurrency is therefore bounded by state memory,
and long contexts are cheap compared with a full-attention model. (iii) Serving engines manage these
two memories with different page layouts and caching rules: hybrid prefix caching needs state
checkpoints~\cite{liu2026tailreplay,yu2026dasc}, and speculative verification has to roll back
recurrent states~\cite{wang2026hybridspec}.

\paragraph{Serving engines.}
We compare four engines with day-0 Qwen4 support. vLLM~\cite{kwon2023vllm} (PagedAttention, FlashInfer
kernels~\cite{ye2025flashinfer}, a Rust frontend in the \texttt{qwen4} image) is the reference
implementation in the vendor post~\cite{vllm2026qwen4blog,vllm2026qwen4recipe}. SGLang~\cite{zheng2023sglang}
is the engine of the Hugging Face launch post~\cite{hf2026qwen4blog}. TokenSpeed has a published
Qwen4 recipe~\cite{tokenspeed2026recipe}. llama.cpp~\cite{llamacpp} serves GGUF quantizations,
including the n-gram table as a separate CPU-resident tensor~\cite{unsloth2026gguf}.

\paragraph{KV precision on Hopper.}
NVFP4 stores E2M1 values with one FP8 scale per 16 elements, i.e.\ 4.5 bits per value. Hopper GPUs
have no FP4 tensor cores. A recent study reports that the FlashInfer NVFP4 KV path used by vLLM reaches
only 10--19\% of HBM bandwidth on H200 and is slower than FP8~\cite{zhang2026fast4bit}. For hybrid
models the KV cache is only part of decode-time memory traffic~\cite{shin2026joint}.

\section{Related work}
\label{sec:related}

\paragraph{Deployment studies of new open-weight models.}
\citet{kumar2025gptoss} characterised GPT-OSS-20B on a single H100: latency, VRAM and energy against
dense baselines. Our structure follows theirs (a quotable key-facts table, energy per token). We add four
engines, speculative decoding on and off, KV and state accounting as reported by the engines, and power-cap
telemetry. \citet{bi2025gptossgood} evaluated GPT-OSS accuracy with paired McNemar tests, and
\citet{blagojevich2026noise} show that engine, restart and kernel drift alone move quantization comparisons
by up to about 1\% of decisions; we leave accuracy to such studies and measure only serving behaviour. For H100 NVL measurement practice we
follow our own earlier cross-architecture kernel study on the same SKU~\cite{yadav2026cutile}.

\paragraph{Hybrid linear-attention models and their serving.}
Gated DeltaNet~\cite{yang2024gdn} is the recurrent layer in Qwen4. The Qwen3.8-Next report~\cite{qiu2026qwen38next}
describes the design Qwen4 inherits: a 3:1 GDN/attention layout, sparse attention in the attention layers,
and n-gram embedding tables kept off the accelerator. Systems work on hybrids targets their recurrent state.
DASC~\cite{yu2026dasc} and Tail-Replay~\cite{liu2026tailreplay} address prefix caching, which in hybrids
only works at state-checkpoint boundaries. ReplaySSM, SinkState and GDNShift
\cite{liou2026replayssm,jiang2026sinkstate,yu2026gdnshift} propose other state-management schemes.
HybridSpec~\cite{wang2026hybridspec} shows that verification cost in GDN+MoE targets grows quickly with
draft length, which bears on our MTP measurements. \citet{shin2026joint} find that 4-bit KV is
nearly free in GDN hybrids while a 4-bit recurrent state is not. \citet{weng2026lostinrounding} show
that rounding the recurrent state to BF16 makes hybrid reasoning models think longer. That result matters
here because SGLang's recommended Qwen4 flags store the state in BF16, while vLLM keeps the checkpoint's
FP32. \citet{kozyrev2026gdnnvfp4} quantise GDN layers to NVFP4. Chorus~\cite{chung2026chorus} studies
shared n-gram embeddings.

\paragraph{KV-cache precision on Hopper.}
NVFP4 has no hardware support on Hopper. \citet{zhang2026fast4bit} measured that the FlashInfer NVFP4 KV path in vLLM
reaches 10--19\% of memory bandwidth on H200 and is slower than FP8. The vLLM recipe nevertheless serves
Qwen4 with an NVFP4 KV cache by default~\cite{vllm2026qwen4recipe}, and we measure that default as
recommended.

\paragraph{Engines and speculative decoding.}
We compare vLLM~\cite{kwon2023vllm}, SGLang~\cite{zheng2023sglang}, TokenSpeed~\cite{tokenspeed2026recipe}
and llama.cpp~\cite{llamacpp}. vLLM, SGLang and TokenSpeed use FlashInfer kernels~\cite{ye2025flashinfer}.
Qwen4 ships a one-layer multi-token-prediction (MTP) head~\cite{gloeckle2024mtp,deepseek2024v3}, which all
four engines use as a self-speculative draft model~\cite{leviathan2023spec}.

\paragraph{Novelty.}
We searched arXiv on 2026-12-09 for Qwen4, Qwen Sparse Attention, and n-gram embeddings combined with
serving or deployment. We also searched for Gated DeltaNet together with serving, inference or deployment
(queries and raw results in our repository, \codeavail). To our knowledge, as of 2026-12-09, no paper analyses the
deployment of Qwen4-35B-A3B on any GPU. The published performance numbers we found are vendor and community
posts on other hardware, and we list them, clearly separated from our results, in Table~\ref{tab:elsewhere}.

\section{Methodology}
\label{sec:method}

\subsection{Hardware and software}
All primary measurements use a single \textbf{NVIDIA H100 NVL} (94\,GB HBM3, 95{,}830\,MiB visible,
PCIe Gen5 x16, 400\,W board power limit, maximum SM clock 1785\,MHz, ECC on, persistence on) in an
Azure VM with a 40-vCPU AMD EPYC 9V84, 314\,GiB of host RAM and an ext4 managed disk. The OS is Ubuntu
24.04.2 (kernel 6.17) with NVIDIA driver 580.105.08 (CUDA 13.0). We did not lock clocks or change the
power limit. A separate idle application of the machine's owner held $\approx$1.0\,GB of GPU memory
(0\% utilization) throughout. It was left untouched and is included in all memory and idle-power
figures. Appendix~\ref{app:versions} lists software versions. Exact image digests, commits, wheels and
pip freezes are in the repository (\texttt{env/versions.json}).

\subsection{Checkpoints and engines}
We use the official FP8 checkpoint (block-wise $128{\times}128$ FP8 weights, dynamic activation
scaling; revision \texttt{96ea0a8}) and, for llama.cpp, the Q8\_0 GGUF quantization from
\path|unsloth/Qwen4-35B-A3B-GGUF| (\texttt{252c8a4}), which stores the n-gram table in Q8\_0 in its second
file~\cite{unsloth2026gguf}.
Each engine runs its published recommended Qwen4 configuration with three uniform changes:
(a) prefix caching is disabled, and every
synthetic prompt starts with a unique nonce; (b) the context limit is set to 40{,}960 tokens (enough for
every cell); (c) servers bind to localhost and run with the
default sampling-capable OpenAI API. The resulting configurations are:
\begin{itemize}[leftmargin=*,nosep]
  \item \textbf{vLLM}: FP8, NVFP4 KV cache, FP8 indexer cache, MTP with 3 draft tokens and
        \path|index_share_for_mtp_iteration|, Rust frontend, \texttt{--disable-flashinfer-autotune};
        n-gram table in pinned host memory (engine default, \texttt{EngramConfig(cpu\_offload=True)}
        in the log). The GDN state is FP32: for Qwen4, vLLM sets its state cache dtype from the
        checkpoint's \texttt{mamba\_ssm\_dtype} (checked in the image's source).
  \item \textbf{SGLang}: FP8, KV cache \texttt{auto} (BF16; the recommended command sets no KV dtype),
        FP8 indexer, FlashInfer GDN prefill/decode, Triton verify, BF16 GDN state
        (\texttt{--mamba-ssm-dtype bfloat16}), NEXTN speculation with 2 steps, top-$k$ 1 and 3 draft
        tokens; n-gram table in pinned host memory (engine default). SGLang sizes its static pool to
        $\approx$79\% of GPU memory and limits running requests to 48 by default. We keep both
        defaults, so its $c{=}64$ cells run at most 48 requests at a time.
  \item \textbf{TokenSpeed}: FP8, \texttt{flashinfer\_cutlass} MoE backend (the Hopper substitution
        given in the recipe), NVFP4 KV cache, MTP with 3 steps, FP32 GDN state and n-gram table in pinned
        host memory (both engine defaults, from its log), at most 80 running sequences (default). The host
        KVStore tier is disabled, because TokenSpeed does not allow it together with disabled prefix
        caching. On first launch TokenSpeed JIT-compiles its FlashInfer MoE kernels; on our host the slowest launch took
        \startupMaxTsMin\,min before the server became ready (cached afterwards).
  \item \textbf{llama.cpp}: GGUF Q8\_0 (closest to FP8), all layers on GPU (\texttt{-ngl 99}),
        FlashAttention on, F16 KV, unified KV pool, n-gram table on CPU
        (\texttt{-ot per\_layer\_token\_embd=CPU}), built-in MTP head with
        \texttt{--spec-type draft-mtp --spec-draft-n-max 3}, 64 slots. In llama.cpp \texttt{-c} sets the
        \emph{total} unified KV pool. With the MTP draft context, 262,144 tokens is the largest pool we
        could load. At 524,288 tokens the draft context's compute buffer allocation (29.2\,GiB) fails.
        The no-MTP group uses the same pool. llama-server does not queue requests when the
        pool is full: in a test with 64 concurrent 8192/512 requests, all 64 failed with ``context size
        has been exceeded''. We therefore record cells whose
        concurrency\,$\times$\,(prompt\,+\,output) exceeds the pool as \emph{infeasible} and do not run them
        (8192/512 at $c{=}64$; 32768/512 at $c{=}16$ and $64$).
\end{itemize}
The full flag lists are reproduced in Appendix~\ref{app:flags}. Each engine is also run with speculative
decoding disabled.

\subsection{Load generation and workloads}
All engines are driven by the same asyncio, OpenAI-compatible streaming client. It runs a closed loop
with $C$ requests in flight and records send time, every streamed chunk's arrival time, the
server-reported usage (prompt and completion tokens), the finish reason and errors. We do not use any
engine's built-in benchmark for headline numbers. Workloads:
\begin{itemize}[leftmargin=*,nosep]
  \item \textbf{W-fixed} (\texttt{/v1/completions}): prompts of exactly 128, 1024, 8192 or 32{,}768
        tokens (Qwen4 tokenizer) cut from WikiText-103~\cite{merity2016wikitext}, with 128, 256, 512 or
        512 output tokens enforced by \texttt{ignore\_eos} and \texttt{min\_tokens} (vLLM, SGLang,
        TokenSpeed) or \texttt{n\_predict} (llama.cpp). We verified exact token counts against the
        servers' usage fields.
  \item \textbf{W-chat} (\texttt{/v1/chat/completions}, default thinking mode): the first user turn of
        1{,}000 conversations sampled with a fixed seed from ShareGPT52K~\cite{ryoko2023sharegpt}. Prompts
        are truncated to $\le$4{,}096 tokens (median \chatInMedian{} tokens). The output budget is the
        reference reply's length capped at 512 (median \chatOutMedian{}), enforced as above so that
        every engine emits the same number of tokens. Reasoning tokens count as output.
  \item \textbf{W-prefix} (\texttt{/v1/completions}, vLLM only): every request of a repeat starts with the
        same 8{,}192-token prefix, followed by 256 unique prompt tokens and 256 output tokens. Each repeat
        uses a new prefix. We run it on the reference configuration (prefix caching off) and on the same
        configuration with \texttt{--enable-prefix-caching}, at $c{=}1$, 16 and 64.
  \item \textbf{Long-context sweep} (\texttt{/v1/completions}, vLLM only): the server is restarted with a
        context limit of 266{,}240 tokens, once for each KV precision (NVFP4, FP8, BF16). A W-fixed prompt
        of 4K to 256K tokens is followed by 256 output tokens. At $c{=}1$ each repeat is a single request,
        and we report prefill speed as prompt tokens divided by TTFT. For NVFP4 we also run four requests
        at once ($c{=}4$).
  \item \textbf{Needle retrieval} (\texttt{/v1/chat/completions}, same three servers): five sentences of the
        form ``the special magic number for \emph{key} is \emph{value}'' are inserted into a WikiText-103
        haystack of 32K, 128K or 256K tokens around a relative depth of 10\%, 50\% or 90\%, with three
        seeds per cell. The model is asked for all five values with thinking disabled and greedy decoding.
        The score is the fraction of the five values found in the answer.
\end{itemize}
Every request uses the model card's thinking-mode sampling ($T{=}1.0$, top-$p$ 0.95, top-$k$ 20).
Speculative acceptance is therefore measured under sampling, not greedy decoding. The needle test is the
only exception.

\subsection{Metrics}
\label{sec:metrics}
\begin{itemize}[leftmargin=*,nosep]
  \item \textbf{TTFT} = time from sending a request to the first streamed chunk carrying any generated
        text, \emph{including reasoning text}.
  \item \textbf{TPOT} = $(t_\text{last}-t_\text{first})/(n_\text{out}-1)$ per request, with
        $n_\text{out}$ from the server's usage field. Per-user decode speed is $1/\text{TPOT}$.
        Inter-chunk latencies are also recorded. With speculative decoding one chunk may carry several
        tokens.
  \item \textbf{Output throughput} = total output tokens / (last token time $-$ first send time) over
        the measured requests of a repeat. Each repeat sends $\max(\min(8C,256),64)$ requests (4 to 64 full waves) after
        $\max(10,C)$ discarded warm-up requests at the same concurrency.
  \item \textbf{Memory}: engine-reported weight and KV-pool sizes (from server logs), NVML
        \texttt{memory.used} sampled at 10\,Hz (peak), and host RSS of the server process tree (1\,Hz).
  \item \textbf{Capacity probe}: $K$ requests of exactly $L$ prompt tokens and 64 output tokens are
        submitted at once ($L{=}$8K, $K{=}512$; $L{=}$32K, $K{=}160$). We record the peak number of running
        requests reported by the engine's metrics endpoint (4\,Hz). Section~\ref{sec:res:capacity} discusses
        what this does and does not measure.
  \item \textbf{Energy}: NVML total-energy counter (mJ) differenced over the measured window, cross-checked
        against the 10\,Hz power integral. \textbf{GPU board energy only}: CPU, host DRAM, cooling and power
        supply losses are excluded. Idle power is measured for 30\,s before each server launch and reported
        separately. It is never subtracted. $\text{Wh}/10^6\,\text{tok} = E[\text{J}]/3600/n_\text{out}\times10^6$.
  \item \textbf{Cost}: $\text{USD}/10^6\,\text{tok} = P/(\text{tok/s}\times3600)\times10^6$ at reference
        on-demand prices from the RunPod pricing page (read 2026-12-09)~\cite{runpod2026pricing}:
        \textbf{H100 NVL \$3.19/h (the SKU measured)}, H100 PCIe \$2.89/h and H100 SXM \$4.39/h. These are
        illustrative list prices, not what any particular user pays. Storage fees are excluded.
  \item \textbf{Clocks and throttling}: SM/memory clocks, temperature and NVML throttle reasons at
        10\,Hz. We report the fraction of samples that hit the software power cap separately from
        thermal or hardware slowdown.
\end{itemize}

\subsection{Statistics}
Every throughput and energy cell has $n{=}3$ independent repeats on the same server. In the long-context
sweep at $c{=}1$ a repeat is one request, so each point is the mean of three requests. Prompt seeds are derived from a hash of
(cell, repeat), so no prompt is ever reused, even across cells or in warm-up, and no engine's prompt cache can hit. Tables report mean\,$\pm$ the half-width of the 95\% $t$-interval, and figures show the
same intervals as error bars.

\section{Results}
\label{sec:results}

This section reports the engine study (four engines, each with MTP on and off, five workloads,
concurrency 1, 4, 16 and 64, three repeats per cell), one-factor ablations of the vLLM configuration, a
long-context sweep on vLLM, and the memory, power and energy measurements taken during the same runs. Throughout, \emph{single-user speed}
means output tokens per second with one request in flight ($c{=}1$). Every cell that could not be run is listed with its
reason in Appendix~\ref{app:full}.

\subsection{Key facts}
\label{sec:res:keyfacts}
Table~\ref{tab:keyfacts} collects the quantities a deployment decision starts from. Three follow from the
checkpoint alone. First, the GPU holds only \gpuResidentGBFp\,GB of the \ckptGBFp\,GB FP8 checkpoint,
because the \ngramTableGBFp\,GB n-gram table stays in host memory. More than half of the card is therefore
left for KV cache and recurrent state. Second, the QSA cache is small per token: \kvGiBPerMNv\,MiB per 1K
tokens with NVFP4 KV and \kvGiBPerMBf\,MiB with BF16, including the indexer keys. Third, the GDN state is
large and fixed per sequence: \gdnStateMiBFp\,MiB in FP32, whatever the context length. Many short
requests are therefore bounded by state memory, and a few long ones by KV memory.

The measured rows give the operating range of the vLLM reference configuration. With one request in flight it
produces \kfMtpDecodeOne{} output tokens/s on the 1024/256 workload with MTP and \kfNomtpDecodeOne{} without.
At 64 concurrent requests it delivers \kfMtpPeakTok{} tokens/s with MTP, at \kfMtpWh{}\,Wh and
\$\kfMtpUsdNvl{} per million output tokens, and \kfNomtpPeakTok{} tokens/s without MTP, at \kfNomtpWh{}\,Wh
and \$\kfNomtpUsdNvl{}. Time to first token for a single request is \kfTtftAEightk\,ms at an 8K prompt
and \kfTtftAThirtytwok\,ms at a 32K prompt.

\begin{table}[!htbp]
\centering
\caption{Key facts for Qwen4-35B-A3B on one H100 NVL. Every value is derived either from the
checkpoint (safetensors headers, \texttt{config.json}) or from our logged runs; the Source column says
which. Throughput entries are means over 3 repeats\,$\pm$ 95\% $t$-interval half-widths.}
\label{tab:keyfacts}
\small
\begin{adjustbox}{max width=\textwidth}\begin{tabular}{p{6.4cm}p{4.2cm}p{2.6cm}}
\toprule
Quantity & Value & Source \\
\midrule
Checkpoint size (FP8 / BF16) & 60.2 / 113.6 GB & safetensors headers \\
N-gram table (kept in pinned host memory) & 20.5 GB (FP8) & safetensors headers \\
Weights resident on GPU (FP8, excl. table) & 39.7 GB & safetensors headers \\
QSA KV per 1K tokens, BF16 / FP8 / NVFP4 & 20.3 / 10.3 / 5.9 MiB & analytic (config), incl. FP8 indexer \\
GDN recurrent state per sequence (FP32 / BF16) & 60 / 30 MiB & analytic (config) \\
vLLM KV/state pool and its reported max.\ concurrency at 40,960-token requests (NVFP4 KV) & MTP-3: 3.01M tok, 73.5$\times$; no MTP: 5.65M tok, 138.0$\times$ & vLLM start-up log \\
Output tok/s, one request ($c{=}1$), 1024/256 (vLLM MTP-3) & 270\,$\pm$\,4 & 3 repeats \\
Peak output tok/s, 1024/256 (vLLM MTP-3, $c{=}64$) & 2,595\,$\pm$\,84 & 3 repeats \\
Wh / 1M output tokens at that point (vLLM MTP-3) & 41 & NVML energy counter \\
USD / 1M output tokens at that point (vLLM MTP-3), NVL / PCIe / SXM & 0.34 / 0.31 / 0.47 & measured tok/s $\times$ RunPod price \\
Output tok/s, one request ($c{=}1$), 1024/256 (vLLM no MTP) & 222\,$\pm$\,0 & 3 repeats \\
Peak output tok/s, 1024/256 (vLLM no MTP, $c{=}64$) & 3,049\,$\pm$\,27 & 3 repeats \\
Wh / 1M output tokens at that point (vLLM no MTP) & 36 & NVML energy counter \\
USD / 1M output tokens at that point (vLLM no MTP), NVL / PCIe / SXM & 0.29 / 0.26 / 0.40 & measured tok/s $\times$ RunPod price \\
TTFT p50 at 8K prompt, $c{=}1$ (vLLM MTP-3) & 228\,$\pm$\,2 ms & 3 repeats \\
TTFT p50 at 32K prompt, $c{=}1$ (vLLM MTP-3) & 998\,$\pm$\,0 ms & 3 repeats \\
\bottomrule
\end{tabular}
\end{adjustbox}
\end{table}

\subsection{Memory and capacity}
\label{sec:res:capacity}
Table~\ref{tab:capacity} lists what each engine allocates at start-up. All four fit the FP8 (or Q8\_0)
weights with room to spare. They differ mainly in how they size and limit the KV and state pool.

\paragraph{vLLM} reserves \poolGiBVllmMtp\,GiB for one pool of KV and GDN-state pages. It reports
\capPoolMtpM\,M tokens of capacity with MTP and \capPoolNomtpM\,M without, which by its own accounting is
enough for \capConcMtp{} (with MTP) or \capConcNomtp{} (without) concurrent requests of \capMaxLen{} tokens.
Dividing the pool by its reported token count gives \kibPerTokNomtp\,KiB per token without MTP and
\kibPerTokMtp\,KiB with MTP, against \kvGiBPerMNv\,KiB for the QSA KV and indexer keys alone. The pool is
shared: vLLM sizes one page type for both attention KV and GDN state (its log raises the attention block to
2{,}176 tokens and pads the state page to match), so part of each page budget holds recurrent state, and
with MTP the drafter's cache comes from the same pool. The reported token count
also depends on the server's context limit: with the limit raised to 266{,}240 tokens for the long-context
sweep, the same \poolGiBVllmMtp\,GiB pool reports \capPoolLongNvM\,M tokens with MTP. We did not decompose
these differences further. Our analytic per-token figure is therefore a lower bound on what a token costs
in vLLM.

\paragraph{SGLang} keeps BF16 KV and BF16 GDN state in a pool of \poolGiBSglangMtp\,GiB. With MTP it also
allocates intermediate state for each draft step and caps the server at \maxRunSglangMtp{} running
requests; without MTP the same defaults allow \maxRunSglangNomtp. Our $c{=}64$ SGLang cells with MTP
therefore run at most \maxRunSglangMtp{} requests at a time and queue the rest, which shows up as a long
TTFT at $c{=}64$ (Section~\ref{sec:res:engines}).

\paragraph{TokenSpeed} sizes a \poolGiBTsMtp\,GiB cache arena and admits at most \maxRunTsMtp{} sequences
with MTP and \maxRunTsNomtp{} without.

\paragraph{llama.cpp} has a single unified KV pool of \poolTokLlamaMtp\,M tokens shared by 64 slots
(Section~\ref{sec:method}). It rejects requests that overflow the pool instead of queueing them, so the
cells that would overflow are infeasible and were not run.

\paragraph{Memory or admission?} Which limit binds depends on the engine and the prompt length. SGLang
with MTP admits at most \maxRunSglangMtp{} requests, but with 32K prompts its BF16 pool of
\poolTokSglangMtp\,M tokens holds only about \probeSglangThirtytwok{} of them: in a burst of 32K-token
requests it peaked at \probeSglangThirtytwok{} running, a memory bound. TokenSpeed reached its limit of
\maxRunTsMtp{} at both 8K and 32K. Appendix~\ref{app:probe} gives these burst measurements and explains why
the same probe does not measure vLLM's memory capacity.

\begin{table}[!htbp]
\centering
\caption{Memory as reported by each engine at start-up (from its own log) and total GPU memory in use after
start-up (\texttt{nvidia-smi}, including the $\approx$1\,GiB resident non-benchmark process). vLLM's pool
includes the GDN state pages; SGLang's includes KV, GDN state and, with MTP, intermediate draft state;
TokenSpeed logs only the size of its cache arena. ``Max running'' is the engine's limit on concurrently
running requests (llama.cpp: number of slots). ``--'': not logged by the engine.}
\label{tab:capacity}
\small
\begin{adjustbox}{max width=\textwidth}\begin{tabular}{llrrrrr}
\toprule
Engine & KV dtype & Weights on GPU & KV/state pool & Pool size & Max running & GPU used \\
 & & (GiB) & (GiB) & (tokens) & requests & after load (GiB) \\
\midrule
vLLM, MTP-3 & NVFP4 & 37.3 & 49.9 & 3,011,490 & -- & 87.1 \\
vLLM, no MTP & NVFP4 & 36.3 & 51.6 & 5,651,017 & -- & 87.1 \\
SGLang, MTP & BF16 & 36.6 & 27.8 & 1,259,904 & 48 & 79.0 \\
SGLang, no MTP & BF16 & 36.6 & 32.8 & 965,120 & 547 & 80.5 \\
TokenSpeed, MTP-3 & NVFP4 & -- & 41.8 & -- & 80 & 88.1 \\
TokenSpeed, no MTP & NVFP4 & -- & 44.8 & -- & 160 & 88.7 \\
llama.cpp Q8\_0, MTP-3 & F16 & -- & -- & 262,144 & 64 & 76.6 \\
llama.cpp Q8\_0, no MTP & F16 & -- & -- & 262,144 & 64 & 60.3 \\
vLLM, FP8 KV & FP8 & 37.3 & 49.9 & 2,113,991 & -- & 87.1 \\
vLLM, BF16 KV & BF16 & 37.3 & 49.9 & 1,405,300 & -- & 87.1 \\
vLLM, table on GPU & NVFP4 & 56.3 & 30.9 & 1,704,494 & -- & 87.1 \\
\bottomrule
\end{tabular}
\end{adjustbox}
\end{table}

\subsection{Engine comparison}
\label{sec:res:engines}
\begin{figure*}[!htbp]
\centering
\includegraphics[width=\textwidth]{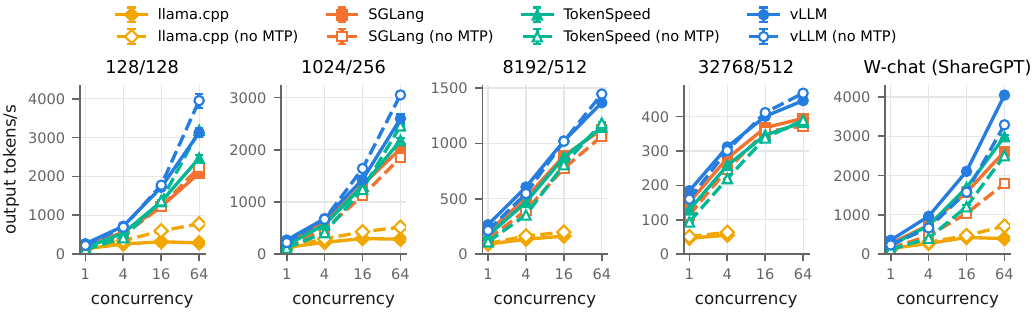}
\caption{Output throughput vs.\ concurrency for the four engines, with (solid) and without (dashed) MTP,
on the five workloads. Error bars: 95\% $t$-intervals over 3 repeats. Missing llama.cpp points at
high concurrency are infeasible cells (Section~\ref{sec:method}).}
\label{fig:engines}
\end{figure*}

Figure~\ref{fig:engines} shows output throughput against concurrency for every engine and workload, and
Table~\ref{tab:engines} (Appendix~\ref{app:engines}) gives the values at $c{=}1$ and $c{=}64$. Figure~\ref{fig:pareto} shows the
resulting trade-off between per-user speed and aggregate throughput on W-chat.

\paragraph{Single user.} With MTP, vLLM is the fastest engine at $c{=}1$ on every workload. On 1024/256 it
produces \tputVllmMidOne{} tokens/s, against \tputSglangMidOne{} for SGLang, \tputTsMidOne{} for TokenSpeed
and \tputLlamaMidOne{} for llama.cpp. On W-chat vLLM reaches \tputVllmChatOne{} tokens/s (TPOT
\tpotVllmChatOne\,ms) and SGLang \tputSglangChatOne{}. Time to first token follows the same order: at an
8K prompt it is \ttftVllmLongOne\,ms for vLLM, \ttftSglangLongOne\,ms for SGLang, \ttftTsLongOne\,ms for
TokenSpeed and \ttftLlamaLongOne\,ms for llama.cpp.

\paragraph{Under load.} At $c{=}64$ vLLM again leads on every workload, but on the fixed-length workloads
it does so without MTP: \tputVllmNoMtpMidSixtyFour{} tokens/s on 1024/256 and \tputVllmNoMtpLongSixtyFour{}
on 8192/512. On W-chat, vLLM with MTP is ahead at \tputVllmChatSixtyFour{} tokens/s. SGLang reaches
\tputSglangMidSixtyFour{} tokens/s on 1024/256, and TokenSpeed \tputTsNoMtpMidSixtyFour{} (without MTP).
SGLang's cap of \maxRunSglangMtp{} running requests with MTP costs latency rather than throughput. At
$c{=}64$ on W-chat its median TTFT is \ttftSglangChatSixtyFour\,ms with MTP and
\ttftSglangNoMtpChatSixtyFour\,ms without, against \ttftVllmChatSixtyFour\,ms for vLLM. At 32K prompts prefill
dominates and the three GPU-native engines come close: \tputVllmXlSixtyFour, \tputSglangXlSixtyFour{} and
\tputTsXlSixtyFour{} tokens/s with MTP.

\paragraph{llama.cpp} scales poorly with concurrency on this model. On 1024/256 it goes from
\tputLlamaMidOne{} tokens/s at $c{=}1$ to \tputLlamaMidSixtyFour{} at $c{=}64$, with TPOT rising to
\tpotLlamaMidSixtyFour\,ms. Its fixed KV pool also rules out the 8192/512 cells at $c{=}64$ and the
32768/512 cells at $c{=}16$ and above. It starts fastest (median \startupMedianLlamaS\,s to ready, against
\startupMedianVllmS\,s for vLLM), but on one H100 it suits a single user or a few, not a shared service.
Without MTP it scales better (\tputLlamaNoMtpMidSixtyFour{} tokens/s at $c{=}64$ on 1024/256;
Section~\ref{sec:res:mtp}).

\paragraph{Latency anomalies.} Median TTFT under load varies far more between engines than throughput does,
and not always in the expected direction. TokenSpeed's TTFT on 8192/512 at $c{=}64$ is
\ttftTsLongSixtyFour\,ms with MTP and \ttftTsNoMtpLongSixtyFour\,ms without, although throughput is similar.
On 32768/512 at $c{=}64$, SGLang's median TTFT is \ttftSglangXlSixtyFour\,ms with MTP and
\ttftSglangNoMtpXlSixtyFour\,ms without, against \ttftVllmXlSixtyFour\,ms for vLLM and
\ttftTsXlSixtyFour\,ms for TokenSpeed. A likely cause is how each scheduler orders prefill and
decode for a burst of long prompts (admission limits, chunked-prefill budget, and whether running decodes
are paused). We report the latencies as measured; we did not instrument the schedulers to attribute them.
\ifhavetschat\else
TokenSpeed's W-chat cells failed. Its gateway could not render the chat template because it could not
import \texttt{transformers}, so every \texttt{/v1/chat/completions} request was rejected. The fixed-length
workloads use \texttt{/v1/completions} and are unaffected. We report no W-chat numbers for TokenSpeed.
\fi

\subsection{Speculative decoding with the built-in MTP head}
\label{sec:res:mtp}
Table~\ref{tab:mtp} isolates MTP. It gives the change in output throughput when MTP is turned on, for the
same engine, workload and concurrency.

\paragraph{Single user.} On vLLM, SGLang and TokenSpeed, MTP raises single-user speed on every workload, by
\mtpGainMinOneGpu--\mtpGainMaxOneGpu\%: on 1024/256 by \mtpGainVllmMidOne\% (vLLM), \mtpGainSglangMidOne\%
(SGLang) and \mtpGainTsMidOne\% (TokenSpeed). llama.cpp is the exception. Its MTP path changes single-user
speed by \mtpGainLlamaMinOne\% to \mtpGainLlamaMaxOne\% and lowers throughput at $c{=}64$ by
\mtpGainLlamaMaxSixtyFour\% to \mtpGainLlamaMinSixtyFour\%, although its acceptance length is similar to the
other engines' (Table~\ref{tab:engines}). Its speculative path appears to cost more per verification step than it saves.

\paragraph{Under load} the effect differs between the two workload types. At $c{=}64$ on 1024/256, MTP changes
throughput by \mtpGainVllmMidSixtyFour\% for vLLM and \mtpGainTsMidSixtyFour\% for TokenSpeed: the GPU is
already saturated, and rejected draft tokens are wasted work. On W-chat it adds \mtpGainVllmChatSixtyFour\%
for vLLM, \mtpGainSglangChatSixtyFour\% for SGLang and \mtpGainTsChatSixtyFour\% for TokenSpeed. Acceptance was
also higher on W-chat:
\accVllmChat{} tokens per step for vLLM and \accSglangChat{} for SGLang, against \accVllmMid{} and
\accSglangMid{} on 1024/256.

We do not attribute this difference to the text alone. The two workload types also differ in endpoint
(chat template vs.\ raw completion), in thinking mode (W-chat generates reasoning text; the fixed workloads
continue WikiText), in output length, and in how generation is forced: the fixed workloads ignore
end-of-sequence for their whole output, while W-chat forces generation only up to the reference reply's
length. Any of these can change acceptance. What the data do show is that the engines' default of enabling
MTP is right for single-user serving, and that a saturated server should measure MTP on its own traffic
before keeping it on.

\begin{table*}[!htbp]
\centering
\caption{Effect of MTP: change in output throughput with MTP on relative to MTP off (same engine, workload
and concurrency; means over 3 repeats). MTP depth is 3 draft tokens for vLLM, TokenSpeed and llama.cpp and
2 steps for SGLang. ``--'': one of the two cells is missing (infeasible, failed or not run).}
\label{tab:mtp}
\small
\begin{adjustbox}{max width=\textwidth}\begin{tabular}{lrrrrrrrrrr}
\toprule
Engine & \multicolumn{2}{c}{128/128} & \multicolumn{2}{c}{1024/256} & \multicolumn{2}{c}{8192/512} & \multicolumn{2}{c}{32768/512} & \multicolumn{2}{c}{W-chat} \\
 & $c{=}1$ & $c{=}64$ & $c{=}1$ & $c{=}64$ & $c{=}1$ & $c{=}64$ & $c{=}1$ & $c{=}64$ & $c{=}1$ & $c{=}64$ \\
\midrule
vLLM & +19\% & -21\% & +22\% & -15\% & +25\% & -5\% & +15\% & -5\% & +52\% & +23\% \\
SGLang & +43\% & -7\% & +47\% & +9\% & +45\% & +6\% & +33\% & +6\% & +76\% & +46\% \\
TokenSpeed & +47\% & -22\% & +50\% & -11\% & +50\% & -3\% & +38\% & -2\% & +88\% & +19\% \\
llama.cpp & -13\% & -63\% & +0\% & -45\% & -6\% & -- & -10\% & -- & +11\% & -44\% \\
\bottomrule
\end{tabular}
\end{adjustbox}
\end{table*}

\subsection{vLLM ablations: KV precision, MTP depth and prefix caching}
\label{sec:res:ablation}
Table~\ref{tab:ablation} changes one setting of the vLLM reference configuration at a time.

\paragraph{KV precision.} NVFP4 has no hardware support on Hopper, and a kernel study measured the FlashInfer
NVFP4 KV path in vLLM as slower than FP8 on H200~\cite{zhang2026fast4bit}. On this model the choice barely
matters for throughput. FP8 KV changes throughput by \ablKvFpMidOneDelta\% on 1024/256 at $c{=}1$ and
\ablKvFpLongSixtyFourDelta\% on 8192/512 at $c{=}64$; BF16 KV by \ablKvBfMidOneDelta\% and
\ablKvBfLongSixtyFourDelta\%. Only the 10 QSA layers have a KV cache, and each query reads at most
2{,}048 selected tokens, so KV reads are a small part of each decode step. What KV precision does change is
capacity: in the same \poolGiBVllmMtp\,GiB pool vLLM reports \capPoolMtpM\,M tokens with NVFP4,
\capPoolKvFpM\,M with FP8 and \capPoolKvBfM\,M with BF16 (Table~\ref{tab:capacity}), so NVFP4 holds
\capRatioNvBf{} times as many tokens as BF16. Prefill is the one place where we measured a speed cost for
NVFP4 (Section~\ref{sec:res:longctx}).

\begin{figure}[!htbp]
\centering
\includegraphics[width=0.62\textwidth]{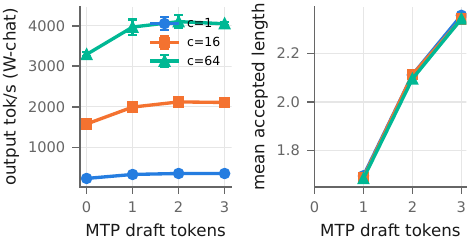}
\caption{vLLM with 0--3 MTP draft tokens on W-chat: output throughput at $c{=}1$, 16 and 64 (left) and
mean accepted length per verification step (right).}
\label{fig:mtp}
\end{figure}

\paragraph{MTP depth.} The vLLM recipe drafts three tokens. Two draft tokens gave the same or higher mean
throughput than three in all \mtpTwoVsThreeCells{} cells where we ran both (three workloads at $c{=}1$, 16
and 64), by \mtpTwoVsThreeMin\% to \mtpTwoVsThreeMax\%: \ablMtpTwoMidOneDelta\% for a single user on
1024/256, \ablMtpTwoMidSixtyFourDelta\% at $c{=}64$ on 1024/256, and \ablMtpTwoChatOneDelta\% and
\ablMtpTwoChatSixtyFourDelta\% on W-chat. Most of these differences are within the run-to-run intervals, so
the supported statement is that the third draft token buys nothing on this GPU, not that two is reliably
faster. With one draft token, vLLM gains \ablMtpOneMidSixtyFourDelta\% at $c{=}64$ on 1024/256 but loses
\ablMtpOneChatOneDelta\% for a single W-chat user. Acceptance length grows with depth
(Figure~\ref{fig:mtp}), but under load the extra drafts are wasted work when they are rejected. No depth
beats MTP off on the fixed-length workloads at $c{=}64$.

\paragraph{Prefix caching.} All other measurements run with prefix caching off. On the W-prefix workload,
where every request shares an 8{,}192-token prefix, turning it on raises vLLM throughput from
\prefixOffTputSixtyFour{} to \prefixOnTputSixtyFour{} tokens/s at $c{=}64$ (\prefixGainSixtyFour{} times) and
from \prefixOffTputSixteen{} to \prefixOnTputSixteen{} at $c{=}16$ (\prefixGainSixteen{} times). Median TTFT
falls from \prefixOffTtftSixtyFour\,ms to \prefixOnTtftSixtyFour\,ms at $c{=}64$ and from
\prefixOffTtftOne\,ms to \prefixOnTtftOne\,ms for a single user. This is the largest effect of any single
setting we changed. On the workloads without a shared prefix, enabling prefix caching changes throughput by
at most 1\% (for example \ablPrefixOnMidSixtyFourDelta\% on 1024/256 and \ablPrefixOnChatSixtyFourDelta\% on
W-chat at $c{=}64$), so it costs nothing measurable when it cannot hit.

\paragraph{Other settings.} The indexer KV dtype and moving the n-gram table onto the GPU each change
throughput by at most a few percent, about the size of our run-to-run spread. Keeping the table in host
memory costs nothing measurable here and frees \ngramTableGBFp\,GB of GPU memory.

\begin{table}[!htbp]
\centering
\caption{One-factor ablations on the vLLM reference configuration: output tokens/s (mean of 3 repeats) and
change relative to the reference at the same workload and concurrency. Changes of a few percent are within
run-to-run variation.}
\label{tab:ablation}
\small
\begin{adjustbox}{max width=\textwidth}\begin{tabular}{lrrrrrr}
\toprule
Configuration & \multicolumn{2}{c}{1024/256} & \multicolumn{2}{c}{8192/512} & \multicolumn{2}{c}{W-chat} \\
 & $c{=}1$ & $c{=}64$ & $c{=}1$ & $c{=}64$ & $c{=}1$ & $c{=}64$ \\
\midrule
reference (NVFP4 KV, FP8 indexer, MTP-3, prefix off, table on host) & 270 & 2,595 & 265 & 1,367 & 355 & 4,050 \\
KV cache FP8 & 272 (+1\%) & 2,653 (+2\%) & 267 (+1\%) & 1,439 (+5\%) & 356 (+0\%) & 4,028 (-1\%) \\
KV cache BF16 (auto) & 275 (+2\%) & 2,615 (+1\%) & 270 (+2\%) & 1,386 (+1\%) & 358 (+1\%) & 4,014 (-1\%) \\
MTP off & 222 (-18\%) & 3,049 (+17\%) & 213 (-20\%) & 1,446 (+6\%) & 233 (-34\%) & 3,293 (-19\%) \\
MTP 1 draft token & 285 (+5\%) & 2,876 (+11\%) & 273 (+3\%) & 1,437 (+5\%) & 332 (-6\%) & 3,969 (-2\%) \\
MTP 2 draft tokens & 286 (+6\%) & 2,726 (+5\%) & 276 (+4\%) & 1,410 (+3\%) & 356 (+0\%) & 4,103 (+1\%) \\
indexer KV dtype auto & 270 (+0\%) & 2,641 (+2\%) & 265 (-0\%) & 1,363 (-0\%) & 356 (+0\%) & 3,992 (-1\%) \\
n-gram table on GPU & 271 (+0\%) & 2,668 (+3\%) & 267 (+1\%) & 1,331 (-3\%) & 358 (+1\%) & 4,040 (-0\%) \\
\bottomrule
\end{tabular}
\end{adjustbox}
\end{table}

\subsection{Long context}
\label{sec:res:longctx}
\begin{figure*}[!htbp]
\centering
\includegraphics[width=\textwidth]{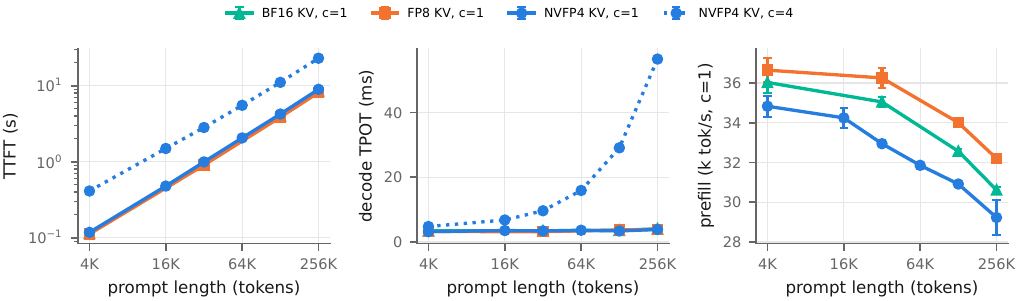}
\caption{vLLM long-context sweep with NVFP4, FP8 and BF16 KV caches: TTFT (left, log scale), mean decode
TPOT (middle) and prefill speed at $c{=}1$ (right) against prompt length. Solid lines: one request at a time;
dotted: four NVFP4 requests at once. Each $c{=}1$ point is the mean of three single-request repeats; error
bars are 95\% $t$-intervals.}
\label{fig:longctx}
\end{figure*}

Figure~\ref{fig:longctx} sweeps the prompt length from 4K to 256K tokens on vLLM with each KV precision.

\paragraph{Decode speed does not depend on prompt length for a single request.} At $c{=}1$ the mean TPOT
stays between \lcTpotMinAll{} and \lcTpotMaxAll\,ms at every length and KV precision. This is what the
architecture predicts: the GDN layers carry a fixed-size state, and each QSA query reads a bounded number of
selected tokens.

\paragraph{Prefill sets the latency.} TTFT grows nearly linearly with prompt length and reaches
\lcTtftNvMax\,s at 256K tokens with NVFP4 KV (\lcTtftFpMax\,s with FP8). Prefill speed falls from
\lcPrefillNvShort\,K tokens/s at 4K to \lcPrefillNvMax\,K at 256K with NVFP4, from \lcPrefillFpShort\,K to
\lcPrefillFpMax\,K with FP8, and from \lcPrefillBfShort\,K to \lcPrefillBfMax\,K with BF16. NVFP4 is the
slowest of the three at every length, \lcNvPrefillGapMin--\lcNvPrefillGapMax\% below FP8. This is the same
direction as the H200 kernel measurement~\cite{zhang2026fast4bit}, and it is the only place where we see a
speed cost for NVFP4 on this model.

\paragraph{Concurrent long prompts are prefill-bound.} With four 256K-token requests in flight (NVFP4),
mean TPOT rises to \lcTpotNvFourMax\,ms and TTFT to \lcTtftNvFourMax\,s, and aggregate output throughput
is \lcTputNvFourMax{} tokens/s against \lcTputNvOneMax{} for one request: the GPU spends its time on
prefill, and running decodes wait for it.

\paragraph{Retrieval.} As a basic check that the lower-precision KV caches still retrieve from long
contexts, we ran the needle test at 32K, 128K and 256K tokens. All three KV precisions scored
\needleMinScore{} on every prompt (at least \needleMinItems{} prompts each). The test is saturated, so it
shows no loss but cannot rank the precisions; it is not a substitute for an accuracy evaluation.

\subsection{Power, energy and cost}
\label{sec:res:energy}
The H100 NVL's 400\,W board limit binds under load. At $c{=}64$, vLLM, SGLang and TokenSpeed spent at least
\capFracMinSixtyFour\% of telemetry samples at the software power cap on every workload, with mean board
power of at least \powMeanMinSixtyFour\,W. llama.cpp never reached the cap (mean power at most
\powMeanLlamaMaxSixtyFour\,W at $c{=}64$). At $c{=}1$, mean power ranged from \powMeanMinOne{} to
\powMeanMaxOne\,W across engines and workloads, against a median idle draw of \idlePowerMedian\,W with the
model loaded. High-concurrency throughput on this SKU is therefore power-bound, and an SXM H100 with a
higher limit may scale further.

\begin{figure}[!htbp]
\centering
\begin{minipage}[t]{0.49\textwidth}\centering
\includegraphics[width=\linewidth]{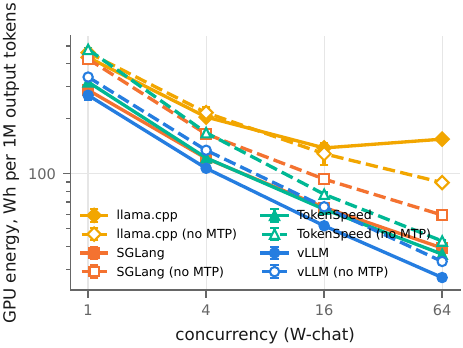}
\caption{GPU board energy per million output tokens vs.\ concurrency (W-chat workload, log scale). Error
bars: 95\% $t$-intervals over 3 repeats.}
\label{fig:energy}
\end{minipage}\hfill
\begin{minipage}[t]{0.49\textwidth}\centering
\includegraphics[width=\linewidth]{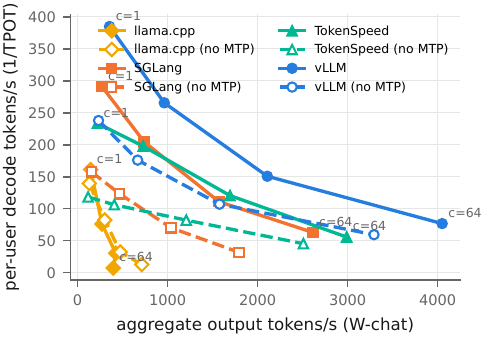}
\caption{Per-user decode speed vs.\ aggregate output throughput on W-chat as concurrency grows from 1 to 64
(labels mark $c{=}1$ and $c{=}64$); up and to the right is better.}
\label{fig:pareto}
\end{minipage}
\end{figure}

Energy per token falls steeply with concurrency (Figure~\ref{fig:energy}). On W-chat, vLLM with MTP uses
\whmVllmChatOne\,Wh per million output tokens at $c{=}1$ and \whmVllmChatSixtyFour\,Wh at $c{=}64$; SGLang
uses \whmSglangChatOne{} and \whmSglangChatSixtyFour\,Wh. At $c{=}1$, MTP lowers energy per token as well as
latency (vLLM without MTP: \whmVllmNoMtpChatOne\,Wh). On 1024/256 at $c{=}64$, llama.cpp needs
\whmLlamaMidSixtyFour\,Wh per million tokens, against \whmVllmNoMtpMidSixtyFour\,Wh for vLLM without MTP.

At list price on an H100 NVL, a million output tokens on 1024/256 at $c{=}64$ costs
\$\usdVllmNoMtpMidSixtyFour{} with vLLM without MTP, \$\usdVllmMidSixtyFour{} with vLLM with MTP,
\$\usdTsNoMtpMidSixtyFour{} with TokenSpeed without MTP, \$\usdSglangMidSixtyFour{} with SGLang with MTP and
\$\usdLlamaNoMtpMidSixtyFour{} with llama.cpp without MTP. These figures assume the GPU is kept fully busy;
Table~\ref{tab:keyfacts} gives the PCIe and SXM price equivalents for vLLM.

\subsection{Numbers reported elsewhere}
\label{sec:res:elsewhere}
Table~\ref{tab:elsewhere} in Appendix~\ref{app:elsewhere} lists the published Qwen4-35B-A3B performance numbers we could verify. They were
measured on other hardware, engines and settings and are \emph{not} comparable to ours or to each other. We
list them only to place our H100 measurements in context.

\section{Discussion}
\label{sec:discussion}

\paragraph{What the hybrid architecture changes for deployment.}
On one H100, Qwen4-35B-A3B behaves less like a 35B model than like a small dense model with an unusual
memory profile. With the n-gram table in host memory, the GPU holds \gpuResidentGBFp\,GB of weights and
reads only the 3B active parameters per token. Per-token KV is a fraction of a conventional decoder's, but
every sequence carries a fixed \gdnStateMiBFp\,MiB recurrent state. The engines resolve this trade-off
differently (Table~\ref{tab:capacity}): vLLM folds state and KV into one paged pool, SGLang caps the number
of running requests, and llama.cpp fixes the total context. Which limit binds depends on the engine and on
prompt length: SGLang's running-request cap binds at 8K prompts and its memory pool at 32K. Our analytic
per-token cost is a lower bound; vLLM's pool implies \kibPerTokNomtp\,KiB per token without MTP and
\kibPerTokMtp\,KiB with it, because state pages and the MTP drafter share the pool.

\paragraph{Speculative decoding is engine- and workload-dependent.}
The built-in MTP head is the largest single-user lever we measured on vLLM, SGLang and TokenSpeed
(Table~\ref{tab:mtp}), but llama.cpp's implementation loses throughput. Under load, MTP helped on our
conversational workload and hurt on the fixed-length one, and fewer draft tokens did better at high
concurrency (Table~\ref{tab:ablation}). The recipe's third draft token did not raise mean throughput in any
cell we measured. The two workloads differ in several ways besides the text, so the
practical advice is to measure MTP on the actual traffic. Because the GPU sits at its power cap under load
(Section~\ref{sec:res:energy}), rejected draft work costs throughput directly.

\paragraph{Hopper and NVFP4.}
NVFP4 KV has no native support on H100, yet on this model it gives the same decode throughput as FP8 and
BF16 within a few percent. With only 10 of 40 layers holding KV and sparse selection in those layers, KV
precision is mainly a capacity decision here: the NVFP4 pool holds \capRatioNvBf{} times the tokens of BF16.
The exception is prefill, where NVFP4 is \lcNvPrefillGapMin--\lcNvPrefillGapMax\% slower than FP8
(Section~\ref{sec:res:longctx}). A deployment dominated by long uncached prompts may prefer FP8.

\paragraph{Prefix caching matters more than any kernel setting.}
On a workload with a shared 8K prefix, prefix caching changed throughput by \prefixGainSixtyFour{} times at
$c{=}64$, against a few percent for KV precision, indexer dtype or table placement. We measured it on vLLM
only. Hybrid models can reuse a prefix only where a recurrent-state checkpoint
exists~\cite{liu2026tailreplay,yu2026dasc}, so the gain on real traffic depends on where prefixes end.

\paragraph{The largest latency differences are probably scheduling, not kernels.}
Throughput differs between the GPU-native engines by tens of percent, but median TTFT under load differs by
an order of magnitude on some cells (Section~\ref{sec:res:engines}). We did not instrument the schedulers, but the pattern
(similar throughput, very different TTFT, sensitivity to admission limits) points to how each engine admits
and interleaves long prefills. The long-context sweep shows the same mechanism inside one engine: four
concurrent 256K prompts give no more output than one (Section~\ref{sec:res:longctx}).

\paragraph{Recommendations.}
Table~\ref{tab:decision} condenses the measurements into configuration choices for one H100 NVL. They hold
for the engine versions in Appendix~\ref{app:versions} and our workloads; Section~\ref{sec:limitations} lists
what they do not cover.

\begin{table*}[!htbp]
\centering
\caption{Decision table for serving Qwen4-35B-A3B on one H100 NVL, from the measurements in
Section~\ref{sec:results}. Throughput is output tokens/s; TTFT is the median.}
\label{tab:decision}
\small
\begin{tabular}{p{3.9cm}p{4.6cm}p{6.6cm}}
\toprule
Goal & Choice & Evidence (this paper) \\
\midrule
Lowest latency for one user & vLLM, FP8, NVFP4 KV, MTP with 2 or 3 draft tokens &
  \tputVllmChatOne{} tok/s and \ttftVllmChatOne\,ms TTFT on W-chat at $c{=}1$ (MTP-3); fastest engine at $c{=}1$ on every
  workload (Table~\ref{tab:engines}) \\
Chat service at high concurrency & vLLM with MTP (2 or 3 draft tokens) &
  \tputVllmChatSixtyFour{} tok/s on W-chat at $c{=}64$, \mtpGainVllmChatSixtyFour\% over no MTP
  (MTP-3, Table~\ref{tab:mtp}) \\
Saturated fixed-length batch work & vLLM without MTP &
  \tputVllmNoMtpMidSixtyFour{} tok/s on 1024/256 at $c{=}64$; with MTP, throughput changes by \mtpGainVllmMidSixtyFour\% \\
SGLang with MTP above \maxRunSglangMtp{} users & raise \texttt{--max-running-requests} or expect queueing &
  default cap of \maxRunSglangMtp{} gives \ttftSglangChatSixtyFour\,ms TTFT at $c{=}64$ on W-chat
  (\ttftSglangNoMtpChatSixtyFour\,ms without MTP) \\
Long prompts (32K) & any of vLLM, SGLang, TokenSpeed; vLLM for first-token latency &
  \tputVllmXlSixtyFour{} / \tputSglangXlSixtyFour{} / \tputTsXlSixtyFour{} tok/s at $c{=}64$ with MTP;
  TTFT \kfTtftAThirtytwok\,ms (vLLM, $c{=}1$) \\
Local or single-user use & llama.cpp (GGUF Q8\_0) without MTP &
  \tputLlamaNoMtpMidOne{} tok/s at $c{=}1$, ready in \startupMedianLlamaS\,s; MTP changes $c{=}64$ throughput
  by \mtpGainLlamaMidSixtyFour\% \\
KV cache dtype on H100 & NVFP4 (default) for capacity; FP8 if long uncached prefill dominates &
  decode throughput within a few percent (Table~\ref{tab:ablation}); NVFP4 pool holds \capRatioNvBf{} times
  the tokens of BF16; NVFP4 prefill \lcNvPrefillGapMin--\lcNvPrefillGapMax\% slower than FP8 \\
Requests share a long prefix & enable prefix caching (vLLM) &
  \prefixOffTputSixtyFour{} to \prefixOnTputSixtyFour{} tok/s and \prefixOffTtftSixtyFour{} to
  \prefixOnTtftSixtyFour\,ms TTFT at $c{=}64$ with a shared 8K prefix; no cost without one \\
Prompts up to 256K & plan for prefill time, not decode speed &
  TPOT \lcTpotMinAll--\lcTpotMaxAll\,ms at every length ($c{=}1$); TTFT \lcTtftNvMax\,s at 256K \\
MTP depth (vLLM) & 2 draft tokens is a safe default; 1 only for saturated fixed-length work &
  2 vs.\ 3 draft tokens: \mtpTwoVsThreeMin\% to +\mtpTwoVsThreeMax\% in \mtpTwoVsThreeCells{} cells; 1 draft
  token: \ablMtpOneMidSixtyFourDelta\% at $c{=}64$ on 1024/256, \ablMtpOneChatOneDelta\% for one W-chat user \\
Energy per token & batch requests &
  \whmVllmChatOne{} vs.\ \whmVllmChatSixtyFour\,Wh per 1M tokens at $c{=}1$ vs.\ $c{=}64$ (vLLM, W-chat) \\
\bottomrule
\end{tabular}
\end{table*}

\section{Limitations}
\label{sec:limitations}

\begin{itemize}[leftmargin=*,nosep]
  \item \textbf{One GPU SKU.} All measurements are on one H100 NVL: 94\,GB HBM3, PCIe, and a board power cap
        of 400\,W that our telemetry shows is reached under load (Section~\ref{sec:res:energy}). An H100 SXM
        has 80\,GB, higher bandwidth and a 700\,W limit. Its absolute numbers will differ, and its capacity is
        lower. We do not claim SXM numbers. A non-benchmark process of about 1\,GiB was resident on the GPU throughout.
  \item \textbf{Day-0 software.} Every engine runs a build released within a week of the model, and two
        of them are development or nightly builds (Table~\ref{tab:versions}). Kernel choices, default
        flags and MTP handling are likely to change quickly, and the engine ranking may change with them.
  \item \textbf{Engines are not configured identically.} We follow each engine's own recipe and change only
        what the comparison requires: prefix caching off and the same context limit. As a result the KV
        dtype (BF16 for SGLang, NVFP4 for vLLM and TokenSpeed, F16 for llama.cpp), MTP depth (2 for SGLang,
        3 elsewhere), concurrency limits and the GDN-state precision differ between engines. Our comparison
        treats engines \emph{as recommended}, not kernels at equal settings.
  \item \textbf{Synthetic and substituted workloads.} The fixed-length workloads use WikiText-103 text with
        forced output lengths (\texttt{ignore\_eos}), so speculative acceptance on them may differ from
        acceptance on natural replies. The conversational workload uses a ShareGPT mirror rather than the
        ShareGPT\_V3 file common in serving benchmarks.
  \item \textbf{Energy scope.} Energy is the GPU board energy counter only. It excludes host CPU, DRAM and
        PCIe traffic, including the gathers from the \ngramTableGBFp\,GB n-gram table that vLLM and SGLang keep in
        host memory. Cost per token assumes a fully used rented GPU at list price.
  \item \textbf{llama.cpp runs GGUF Q8\_0, not FP8.} Its row in the engine comparison changes the weight format,
        the engine and the n-gram table storage together. It shows what a llama.cpp user gets, not the
        effect of any one of these.
  \item \textbf{Throughput and efficiency only.} We do not measure output quality, apart from a saturated
        needle-retrieval check on vLLM (Section~\ref{sec:res:longctx}). All engines serve the same
        FP8 (or Q8\_0) weights with the vendor-recommended KV dtype, and the model is post-trained for an NVFP4 KV
        cache~\cite{vllm2026qwen4blog}, but we did not verify that each configuration preserves accuracy.
        Ablations cover vLLM only. Quantized-weight accuracy and the cost of reasoning effort are outside
        the scope of this paper.
  \item \textbf{Long context and prefix caching are vLLM-only and narrow.} The long-context sweep covers
        one engine, one or four requests at a time, and three single-request repeats per point; the engine
        comparison stops at 32K-token prompts. Prefix caching was measured with one synthetic workload in
        which every request shares the same 8K prefix, which is the best case for a cache.
  \item \textbf{Capacity is engine-reported.} The memory capacities in Table~\ref{tab:capacity} are each
        engine's own accounting. Our burst probe measures admission under a prefill burst, not memory
        capacity (Appendix~\ref{app:probe}).
  \item \textbf{Repeats share a server.} The three repeats of each cell run on the same server instance, so
        the confidence intervals cover run-to-run but not launch-to-launch variation.
  \item \textbf{MTP workload confounds.} The fixed and conversational workloads differ in endpoint, thinking
        mode, output length and forced generation, so the acceptance difference between them is not
        attributable to text alone (Section~\ref{sec:res:mtp}).
  \item \textbf{Not covered.} Multi-GPU serving, vision inputs and tool calling.
\end{itemize}

\section{Conclusion}
\label{sec:conclusion}
We measured Qwen4-35B-A3B on a single H100 NVL across four inference engines, with and without its
built-in MTP drafter, on fixed-length and conversational workloads from one to 64 concurrent requests.
With the n-gram table in host memory the model fits comfortably; how many users one GPU can serve then
depends on each engine's pool accounting and admission limits as much as on the model. vLLM had the highest throughput in every
measured setting: \tputVllmChatOne{} tokens/s for a single chat user and up to \tputVllmChatSixtyFour{}
tokens/s at 64 concurrent chat requests, at \whmVllmChatSixtyFour\,Wh per million output tokens. MTP is
worth enabling for a single user on vLLM, SGLang and TokenSpeed but not on llama.cpp; under load its value
depends on the workload and the draft depth, and two draft tokens did as well as the default three. On
Hopper the NVFP4 KV cache costs no measurable decode throughput against FP8 or BF16 for this model and holds
\capRatioNvBf{} times the tokens of BF16, but its prefill is \lcNvPrefillGapMin--\lcNvPrefillGapMax\% slower
than FP8. Prefix caching raised throughput \prefixGainSixtyFour-fold on a shared-prefix workload, more than
any other setting. Single-request decode speed stayed flat up to 256K-token prompts. Under load the GPU runs at its
400\,W cap. The harness, raw logs and every number's generating script are \codeavail{}, so that these
measurements can be repeated as the engines evolve.

\bibliographystyle{plainnat}
\bibliography{references}

\clearpage
\appendix
\section{Software versions}
\label{app:versions}
\begin{table}[!htbp]
\centering
\caption{Software versions (full pins, digests and pip freezes in \texttt{env/versions.json}).}
\label{tab:versions}
\small
\begin{tabular}{p{1.6cm}p{6.2cm}p{4.6cm}}
\toprule
Component & Version & Notes \\
\midrule
vLLM & \texttt{0.1.dev26393+gf247de72b} (image \texttt{vllm/vllm-openai:qwen4}) & torch 2.14.0+cu132, FlashInfer 0.7.6 \\
SGLang & \texttt{0.5.24.dev1+gcd1dc28} (image \texttt{lmsysorg/sglang:qwen4}) & torch 2.14.1+cu130, FlashInfer 0.7.4 \\
TokenSpeed & \texttt{0.1.1.post20261209} (nightly wheels) & torch 2.14.0, FlashInfer 0.7.6 \\
llama.cpp & build 13122, commit \texttt{afb813765} & CUDA 13.0 nvcc, sm\_90 \\
Harness & pynvml & own asyncio client \\
\bottomrule
\end{tabular}
\end{table}

\section{Performance numbers reported elsewhere}
\label{app:elsewhere}
\begin{table*}[!htbp]
\centering
\caption{Qwen4-35B-A3B performance numbers reported by others (verbatim from the cited sources; not
measured by us, and not on H100).}
\label{tab:elsewhere}
\scriptsize
\begin{adjustbox}{max width=\textwidth}\begin{tabular}{p{2.1cm}p{1.9cm}p{2.1cm}p{1.5cm}p{3.0cm}rp{3.2cm}}
\toprule
Hardware & Engine & Precision & Spec. & Workload & Output tok/s & Notes \\
\midrule
1x B300 & vLLM (qwen4 image) & FP8, NVFP4 KV & MTP-3 & SPEED-Bench qualitative, c=1~\cite{vllm2026qwen4blog} & 514 & P50 TPOT 1.91 ms, P50 TTFT 46 ms, 2.25 tokens accepted/step \\
1x B300 & vLLM (qwen4 image) & FP8, NVFP4 KV & MTP-3 & SPEED-Bench qualitative, c=4~\cite{vllm2026qwen4blog} & 336 & P50 TPOT 2.81 ms, P50 TTFT 62 ms \\
1x GB200 & vLLM & BF16 weights, NVFP4 KV & MTP-3 & uncached 8K in / 1K out, c=1 / c=32~\cite{vllm2026qwen4blog} & 701 / 4,251 & batch invariance off \\
1x H200 (141 GB) & vLLM & BF16 & MTP-2 & single request / 64 concurrent~\cite{hf2026qwen4blog} & $\sim$330 / $\sim$2,660 & $\sim$90 ms TTFT (single) \\
1x H200 (141 GB) & SGLang & BF16 & NEXTN (2 steps, 3 draft tokens) & single request / 64 concurrent~\cite{hf2026qwen4blog} & $\sim$260 / $\sim$2,180 & $\sim$80 ms TTFT (single) \\
1x PPU-ZW810E (96 GiB) & vLLM 0.34.1.dev1 & BF16 & MTP-3 & ShareGPT, c=1 / c=8~\cite{gpustack2026ppu} & 147.60 / 498.00 & TPOT 6.79 / 15.80 ms; single run, shared node \\
1x PPU-ZW810E (96 GiB) & SGLang 0.5.23+qwen4 & BF16 & NEXTN 3/1/4 & ShareGPT, c=1 / c=8~\cite{gpustack2026ppu} & 138.63 / 216.96 & TPOT 7.23 / 32.31 ms \\
1x B200 & llama.cpp & GGUF UD-Q4\_K\_XL & none / built-in MTP (3 draft) & greedy, single stream~\cite{unsloth2026gguf} & 146.6 / 220.8 & MTP/README.md \\
2x AMD (R9700 + 9070 XT, ROCm) & llama.cpp b13009 & GGUF UD-Q6\_K\_XL, F16 KV & MTP n-max 2 & single stream, empty / $\sim$124K depth~\cite{kr4ckhe4d2026amd} & 105.8 / 71.3 & prefill at 124K: 2,262 tok/s \\
\bottomrule
\end{tabular}
\end{adjustbox}
\end{table*}

\section{Engine comparison at $c{=}1$ and $c{=}64$}
\label{app:engines}
\begin{table}[!htbp]
\centering
\caption{Engine comparison at $c{=}1$ and $c{=}64$: mean\,$\pm$\,95\% $t$-interval half-width over 3 repeats.
Acceptance length is the mean number of tokens emitted per verification step at $c{=}1$, from the engines'
counters (vLLM, TokenSpeed) or server log (SGLang), or per request (llama.cpp). ``--'' marks a cell that
was infeasible, failed or not run, or a quantity the engine does not report; Appendix~\ref{app:full}
gives every cell.}
\label{tab:engines}
\small
\begin{adjustbox}{max width=\textwidth}\begin{tabular}{llrrrrr}
\toprule
Engine & Workload & \multicolumn{2}{c}{Output tok/s} & TTFT p50 (ms) & TPOT p50 (ms) & Accept. len. \\
 & (in/out) & $c{=}1$ & $c{=}64$ & $c{=}1$ & $c{=}1$ & $c{=}1$ \\
\midrule
vLLM & 128/128 & 268\,$\pm$\,9 & 3,128\,$\pm$\,121 & 31\,$\pm$\,5 & 3.61\,$\pm$\,0.12 & 1.83 \\
 & 1024/256 & 270\,$\pm$\,4 & 2,595\,$\pm$\,84 & 85\,$\pm$\,4 & 3.40\,$\pm$\,0.02 & 1.88 \\
 & 8192/512 & 265\,$\pm$\,7 & 1,367\,$\pm$\,17 & 228\,$\pm$\,2 & 3.38\,$\pm$\,0.10 & 1.94 \\
 & 32768/512 & 184\,$\pm$\,6 & 447\,$\pm$\,1 & 998\,$\pm$\,0 & 3.51\,$\pm$\,0.16 & 1.90 \\
 & W-chat & 355\,$\pm$\,25 & 4,050\,$\pm$\,38 & 31\,$\pm$\,0 & 2.67\,$\pm$\,0.03 & 2.36 \\
\midrule
vLLM (no MTP) & 128/128 & 225\,$\pm$\,1 & 3,952\,$\pm$\,180 & 23\,$\pm$\,0 & 4.20\,$\pm$\,0.01 & -- \\
 & 1024/256 & 222\,$\pm$\,0 & 3,049\,$\pm$\,27 & 81\,$\pm$\,1 & 4.20\,$\pm$\,0.00 & -- \\
 & 8192/512 & 213\,$\pm$\,0 & 1,446\,$\pm$\,5 & 228\,$\pm$\,1 & 4.26\,$\pm$\,0.00 & -- \\
 & 32768/512 & 160\,$\pm$\,0 & 468\,$\pm$\,0 & 960\,$\pm$\,1 & 4.32\,$\pm$\,0.00 & -- \\
 & W-chat & 233\,$\pm$\,2 & 3,293\,$\pm$\,52 & 23\,$\pm$\,0 & 4.20\,$\pm$\,0.00 & -- \\
\midrule
SGLang & 128/128 & 216\,$\pm$\,1 & 2,088\,$\pm$\,36 & 49\,$\pm$\,0 & 4.29\,$\pm$\,0.06 & 1.73 \\
 & 1024/256 & 219\,$\pm$\,4 & 2,019\,$\pm$\,27 & 54\,$\pm$\,4 & 4.38\,$\pm$\,0.06 & 1.75 \\
 & 8192/512 & 200\,$\pm$\,5 & 1,125\,$\pm$\,9 & 254\,$\pm$\,1 & 4.55\,$\pm$\,0.15 & 1.77 \\
 & 32768/512 & 151\,$\pm$\,4 & 395\,$\pm$\,1 & 1,059\,$\pm$\,1 & 4.61\,$\pm$\,0.17 & 1.77 \\
 & W-chat & 270\,$\pm$\,11 & 2,615\,$\pm$\,53 & 54\,$\pm$\,1 & 3.44\,$\pm$\,0.10 & 2.11 \\
\midrule
SGLang (no MTP) & 128/128 & 151\,$\pm$\,0 & 2,234\,$\pm$\,2 & 43\,$\pm$\,0 & 6.36\,$\pm$\,0.02 & -- \\
 & 1024/256 & 149\,$\pm$\,0 & 1,851\,$\pm$\,2 & 47\,$\pm$\,0 & 6.56\,$\pm$\,0.01 & -- \\
 & 8192/512 & 137\,$\pm$\,0 & 1,064\,$\pm$\,10 & 240\,$\pm$\,3 & 6.84\,$\pm$\,0.02 & -- \\
 & 32768/512 & 113\,$\pm$\,0 & 373\,$\pm$\,1 & 1,006\,$\pm$\,8 & 6.88\,$\pm$\,0.02 & -- \\
 & W-chat & 154\,$\pm$\,1 & 1,792\,$\pm$\,22 & 45\,$\pm$\,0 & 6.35\,$\pm$\,0.02 & -- \\
\midrule
TokenSpeed & 128/128 & 169\,$\pm$\,7 & 2,471\,$\pm$\,91 & 36\,$\pm$\,0 & 5.82\,$\pm$\,0.22 & 1.84 \\
 & 1024/256 & 174\,$\pm$\,4 & 2,175\,$\pm$\,45 & 58\,$\pm$\,0 & 5.64\,$\pm$\,0.27 & 1.88 \\
 & 8192/512 & 167\,$\pm$\,5 & 1,146\,$\pm$\,7 & 289\,$\pm$\,1 & 5.45\,$\pm$\,0.22 & 1.92 \\
 & 32768/512 & 129\,$\pm$\,4 & 384\,$\pm$\,0 & 1,168\,$\pm$\,1 & 5.52\,$\pm$\,0.31 & 1.89 \\
 & W-chat & 220\,$\pm$\,8 & 2,990\,$\pm$\,37 & 34\,$\pm$\,3 & 4.45\,$\pm$\,0.27 & 2.36 \\
\midrule
TokenSpeed (no MTP) & 128/128 & 115\,$\pm$\,1 & 3,184\,$\pm$\,32 & 31\,$\pm$\,0 & 8.56\,$\pm$\,0.02 & -- \\
 & 1024/256 & 116\,$\pm$\,0 & 2,457\,$\pm$\,24 & 52\,$\pm$\,0 & 8.55\,$\pm$\,0.03 & -- \\
 & 8192/512 & 111\,$\pm$\,0 & 1,183\,$\pm$\,6 & 275\,$\pm$\,3 & 8.48\,$\pm$\,0.04 & -- \\
 & 32768/512 & 94\,$\pm$\,0 & 390\,$\pm$\,1 & 1,135\,$\pm$\,14 & 8.52\,$\pm$\,0.03 & -- \\
 & W-chat & 117\,$\pm$\,0 & 2,508\,$\pm$\,57 & 28\,$\pm$\,3 & 8.54\,$\pm$\,0.02 & -- \\
\midrule
llama.cpp & 128/128 & 138\,$\pm$\,4 & 290\,$\pm$\,18 & 72\,$\pm$\,2 & 6.65\,$\pm$\,0.10 & 1.88 \\
 & 1024/256 & 128\,$\pm$\,5 & 286\,$\pm$\,3 & 259\,$\pm$\,30 & 6.82\,$\pm$\,0.12 & 1.97 \\
 & 8192/512 & 90\,$\pm$\,2 & -- & 1,751\,$\pm$\,24 & 7.75\,$\pm$\,0.14 & 2.01 \\
 & 32768/512 & 46\,$\pm$\,0 & -- & 7,006\,$\pm$\,48 & 7.99\,$\pm$\,0.07 & 1.99 \\
 & W-chat & 146\,$\pm$\,13 & 396\,$\pm$\,8 & 109\,$\pm$\,33 & 6.28\,$\pm$\,0.07 & 2.37 \\
\midrule
llama.cpp (no MTP) & 128/128 & 159\,$\pm$\,1 & 779\,$\pm$\,16 & 65\,$\pm$\,2 & 5.80\,$\pm$\,0.02 & -- \\
 & 1024/256 & 128\,$\pm$\,0 & 517\,$\pm$\,7 & 384\,$\pm$\,35 & 6.32\,$\pm$\,0.14 & -- \\
 & 8192/512 & 96\,$\pm$\,1 & -- & 1,524\,$\pm$\,4 & 7.31\,$\pm$\,0.00 & -- \\
 & 32768/512 & 51\,$\pm$\,0 & -- & 6,135\,$\pm$\,11 & 7.56\,$\pm$\,0.00 & -- \\
 & W-chat & 131\,$\pm$\,2 & 714\,$\pm$\,10 & 93\,$\pm$\,21 & 7.16\,$\pm$\,0.01 & -- \\
\bottomrule
\end{tabular}
\end{adjustbox}
\end{table}

\section{Server command lines}
\label{app:flags}
The exact arguments of the configuration groups in \texttt{configs/matrix.yaml} (the file the harness
executes) that produced results. The \texttt{A\_}, \texttt{B\_} and \texttt{C\_} groups are the engine
comparison, the vLLM ablations and the long-context sweep. \texttt{CAP\_vllm\_auto} and
\texttt{D\_vllm\_fp8\_ref} were run for measurements that this version of the paper does not report. vLLM and SGLang run in the vendor Docker images. Every container gets
\texttt{--gpus device=0 --ipc=host --shm-size 16g --ulimit memlock=-1} and
\texttt{HF\_HUB\_OFFLINE=1}.
\begin{small}\raggedright
\begin{description}[leftmargin=0pt,itemsep=2pt]
\item[\texttt{A\_vllm\_fp8\_mtp3}] (vllm; vllm/vllm-openai:qwen4; model \texttt{Qwen4-35B-A3B-FP8}) \path|--trust-remote-code --no-enable-prefix-caching --tensor-parallel-size 1 --max-model-len 40960 --disable-flashinfer-autotune --kv-cache-dtype nvfp4 --attention-config.indexer_kv_dtype fp8 --enable-auto-tool-choice --tool-call-parser qwen4 --reasoning-parser qwen4 --speculative-config {"method":"mtp","num_speculative_tokens":3,"index_share_for_mtp_iteration":true}| \quad env: \path|VLLM_USE_RUST_FRONTEND=1 VLLM_ENGINE_READY_TIMEOUT_S=3600|
\item[\texttt{A\_vllm\_fp8\_nomtp}] (vllm; vllm/vllm-openai:qwen4; model \texttt{Qwen4-35B-A3B-FP8}) \path|--trust-remote-code --no-enable-prefix-caching --tensor-parallel-size 1 --max-model-len 40960 --disable-flashinfer-autotune --kv-cache-dtype nvfp4 --attention-config.indexer_kv_dtype fp8 --enable-auto-tool-choice --tool-call-parser qwen4 --reasoning-parser qwen4| \quad env: \path|VLLM_USE_RUST_FRONTEND=1 VLLM_ENGINE_READY_TIMEOUT_S=3600|
\item[\texttt{A\_sglang\_fp8\_mtp}] (sglang; lmsysorg/sglang:qwen4; model \texttt{Qwen4-35B-A3B-FP8}) \path|--trust-remote-code --context-length 40960 --disable-radix-cache --qsa-indexer-dtype fp8_e4m3 --linear-attn-prefill-backend flashinfer --linear-attn-decode-backend flashinfer --linear-attn-verify-backend triton --mamba-ssm-dtype bfloat16 --tool-call-parser qwen4 --reasoning-parser qwen4 --speculative-algorithm NEXTN --speculative-num-steps 2 --speculative-eagle-topk 1 --speculative-num-draft-tokens 3 --enable-metrics|
\item[\texttt{A\_sglang\_fp8\_nomtp}] (sglang; lmsysorg/sglang:qwen4; model \texttt{Qwen4-35B-A3B-FP8}) \path|--trust-remote-code --context-length 40960 --disable-radix-cache --qsa-indexer-dtype fp8_e4m3 --linear-attn-prefill-backend flashinfer --linear-attn-decode-backend flashinfer --mamba-ssm-dtype bfloat16 --tool-call-parser qwen4 --reasoning-parser qwen4 --enable-metrics|
\item[\texttt{A\_ts\_fp8\_mtp}] (tokenspeed; TokenSpeed venv; model \texttt{Qwen4-35B-A3B-FP8}) \path|--trust-remote-code --tensor-parallel-size 1 --quantization fp8 --moe-backend flashinfer_cutlass --kv-cache-dtype nvfp4 --speculative-algorithm MTP --speculative-num-steps 3 --max-model-len 40960 --disable-prefix-caching --disable-kvstore --enable-metrics|
\item[\texttt{A\_ts\_fp8\_nomtp}] (tokenspeed; TokenSpeed venv; model \texttt{Qwen4-35B-A3B-FP8}) \path|--trust-remote-code --tensor-parallel-size 1 --quantization fp8 --moe-backend flashinfer_cutlass --kv-cache-dtype nvfp4 --max-model-len 40960 --disable-prefix-caching --disable-kvstore --enable-metrics|
\item[\texttt{A\_llamacpp\_q8\_mtp}] (llamacpp; llama-server build; model \texttt{Qwen4-35B-A3B-Q8\_0-00001-of-00002.gguf}; pool 262,144 tokens) \path|-ngl 99 -fa on --jinja -c 262144 -np 64 --kv-unified --no-cache-prompt --cache-ram 0 -ot per_layer_token_embd=CPU --spec-type draft-mtp --spec-draft-n-max 3|
\item[\texttt{A\_llamacpp\_q8\_nomtp}] (llamacpp; llama-server build; model \texttt{Qwen4-35B-A3B-Q8\_0-00001-of-00002.gguf}; pool 262,144 tokens) \path|-ngl 99 -fa on --jinja -c 262144 -np 64 --kv-unified --no-cache-prompt --cache-ram 0 -ot per_layer_token_embd=CPU|
\item[\texttt{B\_vllm\_kv\_bf16}] (vllm; vllm/vllm-openai:qwen4; model \texttt{Qwen4-35B-A3B-FP8}) \path|--trust-remote-code --no-enable-prefix-caching --tensor-parallel-size 1 --max-model-len 40960 --disable-flashinfer-autotune --kv-cache-dtype auto --attention-config.indexer_kv_dtype fp8 --enable-auto-tool-choice --tool-call-parser qwen4 --reasoning-parser qwen4 --speculative-config {"method":"mtp","num_speculative_tokens":3,"index_share_for_mtp_iteration":true}| \quad env: \path|VLLM_USE_RUST_FRONTEND=1 VLLM_ENGINE_READY_TIMEOUT_S=3600|
\item[\texttt{B\_vllm\_kv\_fp8}] (vllm; vllm/vllm-openai:qwen4; model \texttt{Qwen4-35B-A3B-FP8}) \path|--trust-remote-code --no-enable-prefix-caching --tensor-parallel-size 1 --max-model-len 40960 --disable-flashinfer-autotune --kv-cache-dtype fp8 --attention-config.indexer_kv_dtype fp8 --enable-auto-tool-choice --tool-call-parser qwen4 --reasoning-parser qwen4 --speculative-config {"method":"mtp","num_speculative_tokens":3,"index_share_for_mtp_iteration":true}| \quad env: \path|VLLM_USE_RUST_FRONTEND=1 VLLM_ENGINE_READY_TIMEOUT_S=3600|
\item[\texttt{B\_vllm\_mtp1}] (vllm; vllm/vllm-openai:qwen4; model \texttt{Qwen4-35B-A3B-FP8}) \path|--trust-remote-code --no-enable-prefix-caching --tensor-parallel-size 1 --max-model-len 40960 --disable-flashinfer-autotune --kv-cache-dtype nvfp4 --attention-config.indexer_kv_dtype fp8 --enable-auto-tool-choice --tool-call-parser qwen4 --reasoning-parser qwen4 --speculative-config {"method":"mtp","num_speculative_tokens":1,"index_share_for_mtp_iteration":true}| \quad env: \path|VLLM_USE_RUST_FRONTEND=1 VLLM_ENGINE_READY_TIMEOUT_S=3600|
\item[\texttt{B\_vllm\_mtp2}] (vllm; vllm/vllm-openai:qwen4; model \texttt{Qwen4-35B-A3B-FP8}) \path|--trust-remote-code --no-enable-prefix-caching --tensor-parallel-size 1 --max-model-len 40960 --disable-flashinfer-autotune --kv-cache-dtype nvfp4 --attention-config.indexer_kv_dtype fp8 --enable-auto-tool-choice --tool-call-parser qwen4 --reasoning-parser qwen4 --speculative-config {"method":"mtp","num_speculative_tokens":2,"index_share_for_mtp_iteration":true}| \quad env: \path|VLLM_USE_RUST_FRONTEND=1 VLLM_ENGINE_READY_TIMEOUT_S=3600|
\item[\texttt{B\_vllm\_indexer\_auto}] (vllm; vllm/vllm-openai:qwen4; model \texttt{Qwen4-35B-A3B-FP8}) \path|--trust-remote-code --no-enable-prefix-caching --tensor-parallel-size 1 --max-model-len 40960 --disable-flashinfer-autotune --kv-cache-dtype nvfp4 --enable-auto-tool-choice --tool-call-parser qwen4 --reasoning-parser qwen4 --speculative-config {"method":"mtp","num_speculative_tokens":3,"index_share_for_mtp_iteration":true}| \quad env: \path|VLLM_USE_RUST_FRONTEND=1 VLLM_ENGINE_READY_TIMEOUT_S=3600|
\item[\texttt{B\_vllm\_prefix\_on}] (vllm; vllm/vllm-openai:qwen4; model \texttt{Qwen4-35B-A3B-FP8}) \path|--trust-remote-code --enable-prefix-caching --tensor-parallel-size 1 --max-model-len 40960 --disable-flashinfer-autotune --kv-cache-dtype nvfp4 --attention-config.indexer_kv_dtype fp8 --enable-auto-tool-choice --tool-call-parser qwen4 --reasoning-parser qwen4 --speculative-config {"method":"mtp","num_speculative_tokens":3,"index_share_for_mtp_iteration":true}| \quad env: \path|VLLM_USE_RUST_FRONTEND=1 VLLM_ENGINE_READY_TIMEOUT_S=3600|
\item[\texttt{B\_vllm\_engram\_gpu}] (vllm; vllm/vllm-openai:qwen4; model \texttt{Qwen4-35B-A3B-FP8}) \path|--trust-remote-code --no-enable-prefix-caching --tensor-parallel-size 1 --max-model-len 40960 --disable-flashinfer-autotune --kv-cache-dtype nvfp4 --attention-config.indexer_kv_dtype fp8 --enable-auto-tool-choice --tool-call-parser qwen4 --reasoning-parser qwen4 --engram-config {"cpu_offload": false} --speculative-config {"method":"mtp","num_speculative_tokens":3,"index_share_for_mtp_iteration":true}| \quad env: \path|VLLM_USE_RUST_FRONTEND=1 VLLM_ENGINE_READY_TIMEOUT_S=3600|
\item[\texttt{CAP\_vllm\_auto}] (vllm; vllm/vllm-openai:qwen4; model \texttt{Qwen4-35B-A3B-FP8}) \path|--trust-remote-code --tensor-parallel-size 1 --max-model-len auto --disable-flashinfer-autotune --kv-cache-dtype nvfp4 --attention-config.indexer_kv_dtype fp8 --reasoning-parser qwen4 --speculative-config {"method":"mtp","num_speculative_tokens":3,"index_share_for_mtp_iteration":true}| \quad env: \path|VLLM_USE_RUST_FRONTEND=1 VLLM_ENGINE_READY_TIMEOUT_S=3600|
\item[\texttt{C\_vllm\_long\_nvfp4}] (vllm; vllm/vllm-openai:qwen4; model \texttt{Qwen4-35B-A3B-FP8}) \path|--trust-remote-code --no-enable-prefix-caching --tensor-parallel-size 1 --max-model-len 266240 --disable-flashinfer-autotune --kv-cache-dtype nvfp4 --attention-config.indexer_kv_dtype fp8 --reasoning-parser qwen4 --speculative-config {"method":"mtp","num_speculative_tokens":3,"index_share_for_mtp_iteration":true}| \quad env: \path|VLLM_USE_RUST_FRONTEND=1 VLLM_ENGINE_READY_TIMEOUT_S=3600|
\item[\texttt{C\_vllm\_long\_fp8}] (vllm; vllm/vllm-openai:qwen4; model \texttt{Qwen4-35B-A3B-FP8}) \path|--trust-remote-code --no-enable-prefix-caching --tensor-parallel-size 1 --max-model-len 266240 --disable-flashinfer-autotune --kv-cache-dtype fp8 --attention-config.indexer_kv_dtype fp8 --reasoning-parser qwen4 --speculative-config {"method":"mtp","num_speculative_tokens":3,"index_share_for_mtp_iteration":true}| \quad env: \path|VLLM_USE_RUST_FRONTEND=1 VLLM_ENGINE_READY_TIMEOUT_S=3600|
\item[\texttt{C\_vllm\_long\_bf16}] (vllm; vllm/vllm-openai:qwen4; model \texttt{Qwen4-35B-A3B-FP8}) \path|--trust-remote-code --no-enable-prefix-caching --tensor-parallel-size 1 --max-model-len 266240 --disable-flashinfer-autotune --kv-cache-dtype auto --attention-config.indexer_kv_dtype fp8 --reasoning-parser qwen4 --speculative-config {"method":"mtp","num_speculative_tokens":3,"index_share_for_mtp_iteration":true}| \quad env: \path|VLLM_USE_RUST_FRONTEND=1 VLLM_ENGINE_READY_TIMEOUT_S=3600|
\item[\texttt{D\_vllm\_fp8\_ref}] (vllm; vllm/vllm-openai:qwen4; model \texttt{Qwen4-35B-A3B-FP8}) \path|--trust-remote-code --no-enable-prefix-caching --tensor-parallel-size 1 --max-model-len 40960 --disable-flashinfer-autotune --kv-cache-dtype nvfp4 --attention-config.indexer_kv_dtype fp8 --enable-auto-tool-choice --tool-call-parser qwen4 --reasoning-parser qwen4 --speculative-config {"method":"mtp","num_speculative_tokens":3,"index_share_for_mtp_iteration":true}| \quad env: \path|VLLM_USE_RUST_FRONTEND=1 VLLM_ENGINE_READY_TIMEOUT_S=3600|
\end{description}
\end{small}

\section{Full throughput results}
\label{app:full}
Mean over three repeats with 95\% $t$-intervals, for every engine, workload and concurrency, including infeasible and failed cells.
\begin{footnotesize}
\begin{longtable}{llrrrrrrr}
\toprule
Group & Workload & $c$ & $n$ & Output tok/s & TTFT p50 (s) & TPOT p50 (ms) & tok/s/user & Wh/1M tok \\
\midrule
\endhead
\texttt{A\_llamacpp\_q8\_mtp} & 128/128 & 1 & 3 & 138\,$\pm$\,4 & 0.07\,$\pm$\,0.00 & 6.6\,$\pm$\,0.1 & 157\,$\pm$\,5 & 514 \\
\texttt{A\_llamacpp\_q8\_mtp} & 128/128 & 4 & 3 & 259\,$\pm$\,24 & 0.11\,$\pm$\,0.01 & 14.5\,$\pm$\,1.3 & 71\,$\pm$\,7 & 250 \\
\texttt{A\_llamacpp\_q8\_mtp} & 128/128 & 16 & 3 & 319\,$\pm$\,3 & 0.29\,$\pm$\,0.06 & 48.0\,$\pm$\,1.4 & 22\,$\pm$\,0 & 196 \\
\texttt{A\_llamacpp\_q8\_mtp} & 128/128 & 64 & 3 & 290\,$\pm$\,18 & 1.29\,$\pm$\,0.02 & 206.1\,$\pm$\,13.5 & 5\,$\pm$\,0 & 215 \\
\texttt{A\_llamacpp\_q8\_mtp} & 1K/256 & 1 & 3 & 128\,$\pm$\,5 & 0.26\,$\pm$\,0.03 & 6.8\,$\pm$\,0.1 & 151\,$\pm$\,2 & 539 \\
\texttt{A\_llamacpp\_q8\_mtp} & 1K/256 & 4 & 3 & 226\,$\pm$\,8 & 0.35\,$\pm$\,0.02 & 16.2\,$\pm$\,0.2 & 65\,$\pm$\,1 & 280 \\
\texttt{A\_llamacpp\_q8\_mtp} & 1K/256 & 16 & 3 & 299\,$\pm$\,6 & 0.68\,$\pm$\,0.01 & 50.4\,$\pm$\,1.5 & 21\,$\pm$\,0 & 211 \\
\texttt{A\_llamacpp\_q8\_mtp} & 1K/256 & 64 & 3 & 286\,$\pm$\,3 & 2.43\,$\pm$\,0.11 & 208.6\,$\pm$\,8.0 & 5\,$\pm$\,0 & 224 \\
\texttt{A\_llamacpp\_q8\_mtp} & 8K/512 & 1 & 3 & 90\,$\pm$\,2 & 1.75\,$\pm$\,0.02 & 7.7\,$\pm$\,0.1 & 134\,$\pm$\,3 & 763 \\
\texttt{A\_llamacpp\_q8\_mtp} & 8K/512 & 4 & 3 & 134\,$\pm$\,3 & 2.11\,$\pm$\,0.30 & 25.6\,$\pm$\,0.6 & 42\,$\pm$\,1 & 498 \\
\texttt{A\_llamacpp\_q8\_mtp} & 8K/512 & 16 & 3 & 163\,$\pm$\,5 & 3.18\,$\pm$\,0.10 & 89.6\,$\pm$\,5.9 & 12\,$\pm$\,1 & 427 \\
\texttt{A\_llamacpp\_q8\_mtp} & 32K/512 & 1 & 3 & 46\,$\pm$\,0 & 7.01\,$\pm$\,0.05 & 8.0\,$\pm$\,0.1 & 128\,$\pm$\,5 & 1,657 \\
\texttt{A\_llamacpp\_q8\_mtp} & 32K/512 & 4 & 3 & 55\,$\pm$\,1 & 8.26\,$\pm$\,1.82 & 55.7\,$\pm$\,2.8 & 21\,$\pm$\,3 & 1,394 \\
\texttt{A\_llamacpp\_q8\_mtp} & chat & 1 & 3 & 146\,$\pm$\,13 & 0.11\,$\pm$\,0.03 & 6.3\,$\pm$\,0.1 & 161\,$\pm$\,4 & 433 \\
\texttt{A\_llamacpp\_q8\_mtp} & chat & 4 & 3 & 271\,$\pm$\,7 & 0.21\,$\pm$\,0.01 & 13.3\,$\pm$\,0.5 & 76\,$\pm$\,2 & 204 \\
\texttt{A\_llamacpp\_q8\_mtp} & chat & 16 & 3 & 424\,$\pm$\,29 & 0.36\,$\pm$\,0.03 & 34.8\,$\pm$\,1.9 & 30\,$\pm$\,1 & 138 \\
\texttt{A\_llamacpp\_q8\_mtp} & chat & 64 & 3 & 396\,$\pm$\,8 & 1.37\,$\pm$\,0.30 & 148.1\,$\pm$\,6.3 & 7\,$\pm$\,0 & 155 \\
\texttt{A\_llamacpp\_q8\_nomtp} & 128/128 & 1 & 3 & 159\,$\pm$\,1 & 0.07\,$\pm$\,0.00 & 5.8\,$\pm$\,0.0 & 172\,$\pm$\,0 & 422 \\
\texttt{A\_llamacpp\_q8\_nomtp} & 128/128 & 4 & 3 & 344\,$\pm$\,15 & 0.19\,$\pm$\,0.01 & 9.8\,$\pm$\,0.5 & 101\,$\pm$\,4 & 211 \\
\texttt{A\_llamacpp\_q8\_nomtp} & 128/128 & 16 & 3 & 600\,$\pm$\,48 & 0.47\,$\pm$\,0.10 & 22.6\,$\pm$\,2.1 & 44\,$\pm$\,5 & 114 \\
\texttt{A\_llamacpp\_q8\_nomtp} & 128/128 & 64 & 3 & 779\,$\pm$\,16 & 1.12\,$\pm$\,0.09 & 73.3\,$\pm$\,1.3 & 14\,$\pm$\,0 & 82 \\
\texttt{A\_llamacpp\_q8\_nomtp} & 1K/256 & 1 & 3 & 128\,$\pm$\,0 & 0.38\,$\pm$\,0.03 & 6.3\,$\pm$\,0.1 & 158\,$\pm$\,4 & 493 \\
\texttt{A\_llamacpp\_q8\_nomtp} & 1K/256 & 4 & 3 & 293\,$\pm$\,1 & 0.85\,$\pm$\,0.09 & 10.2\,$\pm$\,0.1 & 97\,$\pm$\,1 & 256 \\
\texttt{A\_llamacpp\_q8\_nomtp} & 1K/256 & 16 & 3 & 428\,$\pm$\,9 & 1.06\,$\pm$\,0.02 & 33.2\,$\pm$\,0.6 & 31\,$\pm$\,1 & 168 \\
\texttt{A\_llamacpp\_q8\_nomtp} & 1K/256 & 64 & 3 & 517\,$\pm$\,7 & 2.02\,$\pm$\,0.01 & 116.0\,$\pm$\,1.7 & 9\,$\pm$\,0 & 139 \\
\texttt{A\_llamacpp\_q8\_nomtp} & 8K/512 & 1 & 3 & 96\,$\pm$\,1 & 1.52\,$\pm$\,0.00 & 7.3\,$\pm$\,0.0 & 137\,$\pm$\,1 & 708 \\
\texttt{A\_llamacpp\_q8\_nomtp} & 8K/512 & 4 & 3 & 164\,$\pm$\,1 & 2.21\,$\pm$\,0.01 & 20.1\,$\pm$\,0.1 & 51\,$\pm$\,0 & 479 \\
\texttt{A\_llamacpp\_q8\_nomtp} & 8K/512 & 16 & 3 & 199\,$\pm$\,6 & 3.48\,$\pm$\,0.20 & 73.3\,$\pm$\,2.9 & 15\,$\pm$\,0 & 389 \\
\texttt{A\_llamacpp\_q8\_nomtp} & 32K/512 & 1 & 3 & 51\,$\pm$\,0 & 6.13\,$\pm$\,0.01 & 7.6\,$\pm$\,0.0 & 132\,$\pm$\,0 & 1,559 \\
\texttt{A\_llamacpp\_q8\_nomtp} & 32K/512 & 4 & 3 & 63\,$\pm$\,1 & 7.42\,$\pm$\,0.15 & 48.5\,$\pm$\,0.9 & 23\,$\pm$\,1 & 1,332 \\
\texttt{A\_llamacpp\_q8\_nomtp} & chat & 1 & 3 & 131\,$\pm$\,2 & 0.09\,$\pm$\,0.02 & 7.2\,$\pm$\,0.0 & 139\,$\pm$\,0 & 460 \\
\texttt{A\_llamacpp\_q8\_nomtp} & chat & 4 & 3 & 302\,$\pm$\,24 & 0.14\,$\pm$\,0.03 & 12.1\,$\pm$\,0.3 & 82\,$\pm$\,3 & 216 \\
\texttt{A\_llamacpp\_q8\_nomtp} & chat & 16 & 3 & 474\,$\pm$\,99 & 0.21\,$\pm$\,0.03 & 32.2\,$\pm$\,5.9 & 32\,$\pm$\,6 & 129 \\
\texttt{A\_llamacpp\_q8\_nomtp} & chat & 64 & 3 & 714\,$\pm$\,10 & 0.45\,$\pm$\,0.08 & 84.8\,$\pm$\,2.9 & 13\,$\pm$\,0 & 89 \\
\texttt{A\_sglang\_fp8\_mtp} & 128/128 & 1 & 3 & 216\,$\pm$\,1 & 0.05\,$\pm$\,0.00 & 4.3\,$\pm$\,0.1 & 238\,$\pm$\,4 & 339 \\
\texttt{A\_sglang\_fp8\_mtp} & 128/128 & 4 & 3 & 566\,$\pm$\,6 & 0.06\,$\pm$\,0.00 & 6.6\,$\pm$\,0.2 & 157\,$\pm$\,2 & 150 \\
\texttt{A\_sglang\_fp8\_mtp} & 128/128 & 16 & 3 & 1,220\,$\pm$\,60 & 0.08\,$\pm$\,0.03 & 12.2\,$\pm$\,0.2 & 85\,$\pm$\,3 & 80 \\
\texttt{A\_sglang\_fp8\_mtp} & 128/128 & 64 & 3 & 2,088\,$\pm$\,36 & 0.79\,$\pm$\,0.13 & 22.0\,$\pm$\,1.4 & 49\,$\pm$\,1 & 48 \\
\texttt{A\_sglang\_fp8\_mtp} & 1K/256 & 1 & 3 & 219\,$\pm$\,4 & 0.05\,$\pm$\,0.00 & 4.4\,$\pm$\,0.1 & 231\,$\pm$\,6 & 357 \\
\texttt{A\_sglang\_fp8\_mtp} & 1K/256 & 4 & 3 & 609\,$\pm$\,4 & 0.07\,$\pm$\,0.00 & 6.2\,$\pm$\,0.0 & 164\,$\pm$\,3 & 154 \\
\texttt{A\_sglang\_fp8\_mtp} & 1K/256 & 16 & 3 & 1,324\,$\pm$\,43 & 0.09\,$\pm$\,0.03 & 11.5\,$\pm$\,0.4 & 90\,$\pm$\,1 & 82 \\
\texttt{A\_sglang\_fp8\_mtp} & 1K/256 & 64 & 3 & 2,019\,$\pm$\,27 & 1.37\,$\pm$\,0.05 & 22.3\,$\pm$\,0.5 & 48\,$\pm$\,1 & 54 \\
\texttt{A\_sglang\_fp8\_mtp} & 8K/512 & 1 & 3 & 200\,$\pm$\,5 & 0.25\,$\pm$\,0.00 & 4.6\,$\pm$\,0.1 & 223\,$\pm$\,8 & 400 \\
\texttt{A\_sglang\_fp8\_mtp} & 8K/512 & 4 & 3 & 508\,$\pm$\,3 & 0.27\,$\pm$\,0.00 & 7.3\,$\pm$\,0.1 & 140\,$\pm$\,2 & 194 \\
\texttt{A\_sglang\_fp8\_mtp} & 8K/512 & 16 & 3 & 888\,$\pm$\,16 & 0.29\,$\pm$\,0.00 & 16.9\,$\pm$\,0.5 & 62\,$\pm$\,1 & 124 \\
\texttt{A\_sglang\_fp8\_mtp} & 8K/512 & 64 & 3 & 1,125\,$\pm$\,9 & 6.15\,$\pm$\,0.11 & 40.3\,$\pm$\,0.9 & 28\,$\pm$\,0 & 98 \\
\texttt{A\_sglang\_fp8\_mtp} & 32K/512 & 1 & 3 & 151\,$\pm$\,4 & 1.06\,$\pm$\,0.00 & 4.6\,$\pm$\,0.2 & 221\,$\pm$\,10 & 579 \\
\texttt{A\_sglang\_fp8\_mtp} & 32K/512 & 4 & 3 & 279\,$\pm$\,3 & 1.09\,$\pm$\,0.00 & 12.2\,$\pm$\,0.2 & 87\,$\pm$\,3 & 372 \\
\texttt{A\_sglang\_fp8\_mtp} & 32K/512 & 16 & 3 & 368\,$\pm$\,1 & 1.26\,$\pm$\,0.34 & 40.6\,$\pm$\,1.2 & 29\,$\pm$\,1 & 299 \\
\texttt{A\_sglang\_fp8\_mtp} & 32K/512 & 64 & 3 & 395\,$\pm$\,1 & 37.33\,$\pm$\,0.53 & 88.8\,$\pm$\,0.8 & 14\,$\pm$\,0 & 279 \\
\texttt{A\_sglang\_fp8\_mtp} & chat & 1 & 3 & 270\,$\pm$\,11 & 0.05\,$\pm$\,0.00 & 3.4\,$\pm$\,0.1 & 291\,$\pm$\,3 & 287 \\
\texttt{A\_sglang\_fp8\_mtp} & chat & 4 & 3 & 740\,$\pm$\,17 & 0.06\,$\pm$\,0.00 & 5.0\,$\pm$\,0.1 & 205\,$\pm$\,2 & 121 \\
\texttt{A\_sglang\_fp8\_mtp} & chat & 16 & 3 & 1,571\,$\pm$\,75 & 0.08\,$\pm$\,0.00 & 9.3\,$\pm$\,0.3 & 111\,$\pm$\,2 & 65 \\
\texttt{A\_sglang\_fp8\_mtp} & chat & 64 & 3 & 2,615\,$\pm$\,53 & 1.79\,$\pm$\,0.34 & 16.8\,$\pm$\,0.3 & 63\,$\pm$\,1 & 39 \\
\texttt{A\_sglang\_fp8\_nomtp} & 128/128 & 1 & 3 & 151\,$\pm$\,0 & 0.04\,$\pm$\,0.00 & 6.4\,$\pm$\,0.0 & 158\,$\pm$\,0 & 415 \\
\texttt{A\_sglang\_fp8\_nomtp} & 128/128 & 4 & 3 & 486\,$\pm$\,4 & 0.08\,$\pm$\,0.00 & 7.7\,$\pm$\,0.1 & 130\,$\pm$\,1 & 157 \\
\texttt{A\_sglang\_fp8\_nomtp} & 128/128 & 16 & 3 & 1,226\,$\pm$\,10 & 0.12\,$\pm$\,0.00 & 12.2\,$\pm$\,0.1 & 82\,$\pm$\,1 & 80 \\
\texttt{A\_sglang\_fp8\_nomtp} & 128/128 & 64 & 3 & 2,234\,$\pm$\,2 & 0.29\,$\pm$\,0.01 & 26.6\,$\pm$\,0.1 & 38\,$\pm$\,0 & 49 \\
\texttt{A\_sglang\_fp8\_nomtp} & 1K/256 & 1 & 3 & 149\,$\pm$\,0 & 0.05\,$\pm$\,0.00 & 6.6\,$\pm$\,0.0 & 153\,$\pm$\,0 & 440 \\
\texttt{A\_sglang\_fp8\_nomtp} & 1K/256 & 4 & 3 & 474\,$\pm$\,2 & 0.13\,$\pm$\,0.00 & 7.9\,$\pm$\,0.0 & 126\,$\pm$\,0 & 168 \\
\texttt{A\_sglang\_fp8\_nomtp} & 1K/256 & 16 & 3 & 1,119\,$\pm$\,9 & 0.44\,$\pm$\,0.00 & 12.7\,$\pm$\,0.1 & 79\,$\pm$\,1 & 92 \\
\texttt{A\_sglang\_fp8\_nomtp} & 1K/256 & 64 & 3 & 1,851\,$\pm$\,2 & 1.13\,$\pm$\,0.01 & 30.1\,$\pm$\,0.2 & 33\,$\pm$\,0 & 59 \\
\texttt{A\_sglang\_fp8\_nomtp} & 8K/512 & 1 & 3 & 137\,$\pm$\,0 & 0.24\,$\pm$\,0.00 & 6.8\,$\pm$\,0.0 & 146\,$\pm$\,0 & 484 \\
\texttt{A\_sglang\_fp8\_nomtp} & 8K/512 & 4 & 3 & 395\,$\pm$\,0 & 0.85\,$\pm$\,0.05 & 8.5\,$\pm$\,0.0 & 116\,$\pm$\,0 & 214 \\
\texttt{A\_sglang\_fp8\_nomtp} & 8K/512 & 16 & 3 & 775\,$\pm$\,3 & 2.39\,$\pm$\,0.17 & 16.1\,$\pm$\,0.2 & 63\,$\pm$\,0 & 137 \\
\texttt{A\_sglang\_fp8\_nomtp} & 8K/512 & 64 & 3 & 1,064\,$\pm$\,10 & 8.30\,$\pm$\,0.07 & 44.0\,$\pm$\,0.4 & 24\,$\pm$\,0 & 104 \\
\texttt{A\_sglang\_fp8\_nomtp} & 32K/512 & 1 & 3 & 113\,$\pm$\,0 & 1.01\,$\pm$\,0.01 & 6.9\,$\pm$\,0.0 & 146\,$\pm$\,0 & 663 \\
\texttt{A\_sglang\_fp8\_nomtp} & 32K/512 & 4 & 3 & 246\,$\pm$\,1 & 2.79\,$\pm$\,0.01 & 10.8\,$\pm$\,0.1 & 95\,$\pm$\,0 & 384 \\
\texttt{A\_sglang\_fp8\_nomtp} & 32K/512 & 16 & 3 & 356\,$\pm$\,2 & 8.94\,$\pm$\,0.06 & 27.5\,$\pm$\,0.3 & 41\,$\pm$\,0 & 304 \\
\texttt{A\_sglang\_fp8\_nomtp} & 32K/512 & 64 & 3 & 373\,$\pm$\,1 & 58.86\,$\pm$\,0.15 & 44.3\,$\pm$\,0.2 & 27\,$\pm$\,0 & 295 \\
\texttt{A\_sglang\_fp8\_nomtp} & chat & 1 & 3 & 154\,$\pm$\,1 & 0.05\,$\pm$\,0.00 & 6.3\,$\pm$\,0.0 & 158\,$\pm$\,1 & 424 \\
\texttt{A\_sglang\_fp8\_nomtp} & chat & 4 & 3 & 468\,$\pm$\,18 & 0.05\,$\pm$\,0.00 & 8.1\,$\pm$\,0.1 & 123\,$\pm$\,1 & 165 \\
\texttt{A\_sglang\_fp8\_nomtp} & chat & 16 & 3 & 1,039\,$\pm$\,32 & 0.06\,$\pm$\,0.00 & 14.5\,$\pm$\,0.3 & 70\,$\pm$\,1 & 93 \\
\texttt{A\_sglang\_fp8\_nomtp} & chat & 64 & 3 & 1,792\,$\pm$\,22 & 0.10\,$\pm$\,0.00 & 32.8\,$\pm$\,1.0 & 32\,$\pm$\,0 & 59 \\
\texttt{A\_ts\_fp8\_mtp} & 128/128 & 1 & 3 & 169\,$\pm$\,7 & 0.04\,$\pm$\,0.00 & 5.8\,$\pm$\,0.2 & 181\,$\pm$\,8 & 413 \\
\texttt{A\_ts\_fp8\_mtp} & 128/128 & 4 & 3 & 539\,$\pm$\,13 & 0.04\,$\pm$\,0.00 & 7.0\,$\pm$\,0.1 & 146\,$\pm$\,6 & 163 \\
\texttt{A\_ts\_fp8\_mtp} & 128/128 & 16 & 3 & 1,349\,$\pm$\,22 & 0.06\,$\pm$\,0.00 & 11.1\,$\pm$\,0.4 & 93\,$\pm$\,3 & 81 \\
\texttt{A\_ts\_fp8\_mtp} & 128/128 & 64 & 3 & 2,471\,$\pm$\,91 & 0.09\,$\pm$\,0.00 & 24.2\,$\pm$\,0.6 & 44\,$\pm$\,1 & 44 \\
\texttt{A\_ts\_fp8\_mtp} & 1K/256 & 1 & 3 & 174\,$\pm$\,4 & 0.06\,$\pm$\,0.00 & 5.6\,$\pm$\,0.3 & 183\,$\pm$\,6 & 422 \\
\texttt{A\_ts\_fp8\_mtp} & 1K/256 & 4 & 3 & 564\,$\pm$\,23 & 0.07\,$\pm$\,0.00 & 6.8\,$\pm$\,0.2 & 153\,$\pm$\,1 & 160 \\
\texttt{A\_ts\_fp8\_mtp} & 1K/256 & 16 & 3 & 1,303\,$\pm$\,16 & 0.08\,$\pm$\,0.00 & 11.7\,$\pm$\,0.2 & 89\,$\pm$\,1 & 84 \\
\texttt{A\_ts\_fp8\_mtp} & 1K/256 & 64 & 3 & 2,175\,$\pm$\,45 & 0.18\,$\pm$\,0.02 & 27.3\,$\pm$\,1.1 & 39\,$\pm$\,1 & 50 \\
\texttt{A\_ts\_fp8\_mtp} & 8K/512 & 1 & 3 & 167\,$\pm$\,5 & 0.29\,$\pm$\,0.00 & 5.4\,$\pm$\,0.2 & 186\,$\pm$\,7 & 457 \\
\texttt{A\_ts\_fp8\_mtp} & 8K/512 & 4 & 3 & 469\,$\pm$\,8 & 0.30\,$\pm$\,0.00 & 7.9\,$\pm$\,0.3 & 131\,$\pm$\,1 & 202 \\
\texttt{A\_ts\_fp8\_mtp} & 8K/512 & 16 & 3 & 873\,$\pm$\,14 & 0.32\,$\pm$\,0.00 & 17.1\,$\pm$\,0.3 & 62\,$\pm$\,1 & 125 \\
\texttt{A\_ts\_fp8\_mtp} & 8K/512 & 64 & 3 & 1,146\,$\pm$\,7 & 0.63\,$\pm$\,0.05 & 51.4\,$\pm$\,0.7 & 23\,$\pm$\,0 & 95 \\
\texttt{A\_ts\_fp8\_mtp} & 32K/512 & 1 & 3 & 129\,$\pm$\,4 & 1.17\,$\pm$\,0.00 & 5.5\,$\pm$\,0.3 & 183\,$\pm$\,9 & 653 \\
\texttt{A\_ts\_fp8\_mtp} & 32K/512 & 4 & 3 & 258\,$\pm$\,4 & 1.19\,$\pm$\,0.00 & 13.0\,$\pm$\,0.2 & 81\,$\pm$\,2 & 394 \\
\texttt{A\_ts\_fp8\_mtp} & 32K/512 & 16 & 3 & 346\,$\pm$\,0 & 1.21\,$\pm$\,0.00 & 42.9\,$\pm$\,0.8 & 28\,$\pm$\,0 & 316 \\
\texttt{A\_ts\_fp8\_mtp} & 32K/512 & 64 & 3 & 384\,$\pm$\,0 & 2.42\,$\pm$\,0.01 & 151.2\,$\pm$\,10.0 & 9\,$\pm$\,0 & 286 \\
\texttt{A\_ts\_fp8\_mtp} & chat & 1 & 3 & 220\,$\pm$\,8 & 0.03\,$\pm$\,0.00 & 4.4\,$\pm$\,0.3 & 234\,$\pm$\,6 & 318 \\
\texttt{A\_ts\_fp8\_mtp} & chat & 4 & 3 & 729\,$\pm$\,1 & 0.04\,$\pm$\,0.00 & 5.1\,$\pm$\,0.3 & 198\,$\pm$\,14 & 122 \\
\texttt{A\_ts\_fp8\_mtp} & chat & 16 & 3 & 1,694\,$\pm$\,22 & 0.06\,$\pm$\,0.00 & 8.5\,$\pm$\,0.2 & 120\,$\pm$\,2 & 64 \\
\texttt{A\_ts\_fp8\_mtp} & chat & 64 & 3 & 2,990\,$\pm$\,37 & 0.10\,$\pm$\,0.01 & 18.7\,$\pm$\,0.4 & 56\,$\pm$\,3 & 36 \\
\texttt{A\_ts\_fp8\_nomtp} & 128/128 & 1 & 3 & 115\,$\pm$\,1 & 0.03\,$\pm$\,0.00 & 8.6\,$\pm$\,0.0 & 118\,$\pm$\,0 & 493 \\
\texttt{A\_ts\_fp8\_nomtp} & 128/128 & 4 & 3 & 422\,$\pm$\,1 & 0.04\,$\pm$\,0.00 & 9.3\,$\pm$\,0.0 & 108\,$\pm$\,0 & 162 \\
\texttt{A\_ts\_fp8\_nomtp} & 128/128 & 16 & 3 & 1,376\,$\pm$\,17 & 0.08\,$\pm$\,0.00 & 11.1\,$\pm$\,0.2 & 90\,$\pm$\,1 & 66 \\
\texttt{A\_ts\_fp8\_nomtp} & 128/128 & 64 & 3 & 3,184\,$\pm$\,32 & 0.24\,$\pm$\,0.00 & 18.3\,$\pm$\,0.5 & 55\,$\pm$\,1 & 34 \\
\texttt{A\_ts\_fp8\_nomtp} & 1K/256 & 1 & 3 & 116\,$\pm$\,0 & 0.05\,$\pm$\,0.00 & 8.5\,$\pm$\,0.0 & 118\,$\pm$\,0 & 501 \\
\texttt{A\_ts\_fp8\_nomtp} & 1K/256 & 4 & 3 & 413\,$\pm$\,2 & 0.13\,$\pm$\,0.00 & 9.3\,$\pm$\,0.0 & 108\,$\pm$\,0 & 169 \\
\texttt{A\_ts\_fp8\_nomtp} & 1K/256 & 16 & 3 & 1,241\,$\pm$\,10 & 0.30\,$\pm$\,0.05 & 11.7\,$\pm$\,0.1 & 87\,$\pm$\,1 & 77 \\
\texttt{A\_ts\_fp8\_nomtp} & 1K/256 & 64 & 3 & 2,457\,$\pm$\,24 & 0.99\,$\pm$\,0.01 & 22.1\,$\pm$\,0.2 & 46\,$\pm$\,1 & 45 \\
\texttt{A\_ts\_fp8\_nomtp} & 8K/512 & 1 & 3 & 111\,$\pm$\,0 & 0.28\,$\pm$\,0.00 & 8.5\,$\pm$\,0.0 & 118\,$\pm$\,0 & 541 \\
\texttt{A\_ts\_fp8\_nomtp} & 8K/512 & 4 & 3 & 353\,$\pm$\,1 & 0.68\,$\pm$\,0.01 & 10.0\,$\pm$\,0.0 & 100\,$\pm$\,0 & 220 \\
\texttt{A\_ts\_fp8\_nomtp} & 8K/512 & 16 & 3 & 807\,$\pm$\,1 & 2.38\,$\pm$\,0.01 & 15.2\,$\pm$\,0.1 & 68\,$\pm$\,0 & 126 \\
\texttt{A\_ts\_fp8\_nomtp} & 8K/512 & 64 & 3 & 1,183\,$\pm$\,6 & 9.17\,$\pm$\,0.20 & 36.3\,$\pm$\,0.4 & 30\,$\pm$\,0 & 93 \\
\texttt{A\_ts\_fp8\_nomtp} & 32K/512 & 1 & 3 & 94\,$\pm$\,0 & 1.13\,$\pm$\,0.01 & 8.5\,$\pm$\,0.0 & 118\,$\pm$\,0 & 742 \\
\texttt{A\_ts\_fp8\_nomtp} & 32K/512 & 4 & 3 & 220\,$\pm$\,0 & 2.87\,$\pm$\,0.03 & 12.6\,$\pm$\,0.0 & 83\,$\pm$\,0 & 414 \\
\texttt{A\_ts\_fp8\_nomtp} & 32K/512 & 16 & 3 & 338\,$\pm$\,1 & 9.82\,$\pm$\,0.01 & 28.2\,$\pm$\,0.1 & 42\,$\pm$\,0 & 315 \\
\texttt{A\_ts\_fp8\_nomtp} & 32K/512 & 64 & 3 & 390\,$\pm$\,1 & 37.62\,$\pm$\,0.03 & 91.0\,$\pm$\,0.4 & 15\,$\pm$\,0 & 281 \\
\texttt{A\_ts\_fp8\_nomtp} & chat & 1 & 3 & 117\,$\pm$\,0 & 0.03\,$\pm$\,0.00 & 8.5\,$\pm$\,0.0 & 118\,$\pm$\,0 & 479 \\
\texttt{A\_ts\_fp8\_nomtp} & chat & 4 & 3 & 408\,$\pm$\,13 & 0.03\,$\pm$\,0.00 & 9.4\,$\pm$\,0.1 & 106\,$\pm$\,1 & 168 \\
\texttt{A\_ts\_fp8\_nomtp} & chat & 16 & 3 & 1,207\,$\pm$\,38 & 0.04\,$\pm$\,0.00 & 12.3\,$\pm$\,0.2 & 82\,$\pm$\,2 & 77 \\
\texttt{A\_ts\_fp8\_nomtp} & chat & 64 & 3 & 2,508\,$\pm$\,57 & 0.06\,$\pm$\,0.01 & 22.8\,$\pm$\,0.3 & 45\,$\pm$\,0 & 43 \\
\texttt{A\_vllm\_fp8\_mtp3} & 128/128 & 1 & 3 & 268\,$\pm$\,9 & 0.03\,$\pm$\,0.00 & 3.6\,$\pm$\,0.1 & 291\,$\pm$\,9 & 330 \\
\texttt{A\_vllm\_fp8\_mtp3} & 128/128 & 4 & 3 & 720\,$\pm$\,27 & 0.05\,$\pm$\,0.00 & 5.2\,$\pm$\,0.1 & 201\,$\pm$\,11 & 138 \\
\texttt{A\_vllm\_fp8\_mtp3} & 128/128 & 16 & 3 & 1,721\,$\pm$\,81 & 0.07\,$\pm$\,0.03 & 8.6\,$\pm$\,0.5 & 121\,$\pm$\,4 & 62 \\
\texttt{A\_vllm\_fp8\_mtp3} & 128/128 & 64 & 3 & 3,128\,$\pm$\,121 & 0.17\,$\pm$\,0.03 & 18.6\,$\pm$\,0.6 & 57\,$\pm$\,3 & 33 \\
\texttt{A\_vllm\_fp8\_mtp3} & 1K/256 & 1 & 3 & 270\,$\pm$\,4 & 0.08\,$\pm$\,0.00 & 3.4\,$\pm$\,0.0 & 301\,$\pm$\,8 & 347 \\
\texttt{A\_vllm\_fp8\_mtp3} & 1K/256 & 4 & 3 & 681\,$\pm$\,16 & 0.10\,$\pm$\,0.00 & 5.5\,$\pm$\,0.3 & 191\,$\pm$\,6 & 145 \\
\texttt{A\_vllm\_fp8\_mtp3} & 1K/256 & 16 & 3 & 1,427\,$\pm$\,47 & 0.11\,$\pm$\,0.00 & 10.7\,$\pm$\,0.2 & 100\,$\pm$\,2 & 73 \\
\texttt{A\_vllm\_fp8\_mtp3} & 1K/256 & 64 & 3 & 2,595\,$\pm$\,84 & 0.28\,$\pm$\,0.00 & 22.8\,$\pm$\,0.5 & 47\,$\pm$\,1 & 41 \\
\texttt{A\_vllm\_fp8\_mtp3} & 8K/512 & 1 & 3 & 265\,$\pm$\,7 & 0.23\,$\pm$\,0.00 & 3.4\,$\pm$\,0.1 & 304\,$\pm$\,11 & 370 \\
\texttt{A\_vllm\_fp8\_mtp3} & 8K/512 & 4 & 3 & 606\,$\pm$\,15 & 0.28\,$\pm$\,0.00 & 6.0\,$\pm$\,0.2 & 174\,$\pm$\,7 & 177 \\
\texttt{A\_vllm\_fp8\_mtp3} & 8K/512 & 16 & 3 & 1,022\,$\pm$\,13 & 0.32\,$\pm$\,0.02 & 14.6\,$\pm$\,0.4 & 74\,$\pm$\,1 & 108 \\
\texttt{A\_vllm\_fp8\_mtp3} & 8K/512 & 64 & 3 & 1,367\,$\pm$\,17 & 0.94\,$\pm$\,0.14 & 42.7\,$\pm$\,1.2 & 27\,$\pm$\,1 & 81 \\
\texttt{A\_vllm\_fp8\_mtp3} & 32K/512 & 1 & 3 & 184\,$\pm$\,6 & 1.00\,$\pm$\,0.00 & 3.5\,$\pm$\,0.2 & 290\,$\pm$\,17 & 548 \\
\texttt{A\_vllm\_fp8\_mtp3} & 32K/512 & 4 & 3 & 312\,$\pm$\,3 & 1.09\,$\pm$\,0.00 & 10.6\,$\pm$\,0.1 & 101\,$\pm$\,1 & 348 \\
\texttt{A\_vllm\_fp8\_mtp3} & 32K/512 & 16 & 3 & 401\,$\pm$\,2 & 1.42\,$\pm$\,0.36 & 36.5\,$\pm$\,2.0 & 33\,$\pm$\,0 & 275 \\
\texttt{A\_vllm\_fp8\_mtp3} & 32K/512 & 64 & 3 & 447\,$\pm$\,1 & 5.01\,$\pm$\,1.15 & 129.3\,$\pm$\,0.2 & 11\,$\pm$\,0 & 247 \\
\texttt{A\_vllm\_fp8\_mtp3} & chat & 1 & 3 & 355\,$\pm$\,25 & 0.03\,$\pm$\,0.00 & 2.7\,$\pm$\,0.0 & 385\,$\pm$\,14 & 269 \\
\texttt{A\_vllm\_fp8\_mtp3} & chat & 4 & 3 & 964\,$\pm$\,11 & 0.05\,$\pm$\,0.00 & 3.9\,$\pm$\,0.2 & 265\,$\pm$\,11 & 107 \\
\texttt{A\_vllm\_fp8\_mtp3} & chat & 16 & 3 & 2,108\,$\pm$\,71 & 0.05\,$\pm$\,0.00 & 6.9\,$\pm$\,0.3 & 151\,$\pm$\,2 & 52 \\
\texttt{A\_vllm\_fp8\_mtp3} & chat & 64 & 3 & 4,050\,$\pm$\,38 & 0.11\,$\pm$\,0.02 & 13.6\,$\pm$\,0.4 & 77\,$\pm$\,2 & 27 \\
\texttt{A\_vllm\_fp8\_nomtp} & 128/128 & 1 & 3 & 225\,$\pm$\,1 & 0.02\,$\pm$\,0.00 & 4.2\,$\pm$\,0.0 & 233\,$\pm$\,1 & 333 \\
\texttt{A\_vllm\_fp8\_nomtp} & 128/128 & 4 & 3 & 693\,$\pm$\,10 & 0.05\,$\pm$\,0.00 & 5.5\,$\pm$\,0.2 & 183\,$\pm$\,3 & 129 \\
\texttt{A\_vllm\_fp8\_nomtp} & 128/128 & 16 & 3 & 1,776\,$\pm$\,60 & 0.12\,$\pm$\,0.06 & 8.1\,$\pm$\,0.3 & 124\,$\pm$\,5 & 59 \\
\texttt{A\_vllm\_fp8\_nomtp} & 128/128 & 64 & 3 & 3,952\,$\pm$\,180 & 0.21\,$\pm$\,0.00 & 14.5\,$\pm$\,0.3 & 69\,$\pm$\,1 & 28 \\
\texttt{A\_vllm\_fp8\_nomtp} & 1K/256 & 1 & 3 & 222\,$\pm$\,0 & 0.08\,$\pm$\,0.00 & 4.2\,$\pm$\,0.0 & 238\,$\pm$\,0 & 355 \\
\texttt{A\_vllm\_fp8\_nomtp} & 1K/256 & 4 & 3 & 669\,$\pm$\,4 & 0.16\,$\pm$\,0.00 & 5.4\,$\pm$\,0.0 & 186\,$\pm$\,2 & 139 \\
\texttt{A\_vllm\_fp8\_nomtp} & 1K/256 & 16 & 3 & 1,640\,$\pm$\,35 & 0.32\,$\pm$\,0.01 & 8.5\,$\pm$\,0.1 & 117\,$\pm$\,1 & 66 \\
\texttt{A\_vllm\_fp8\_nomtp} & 1K/256 & 64 & 3 & 3,049\,$\pm$\,27 & 0.59\,$\pm$\,0.00 & 18.6\,$\pm$\,0.3 & 54\,$\pm$\,0 & 36 \\
\texttt{A\_vllm\_fp8\_nomtp} & 8K/512 & 1 & 3 & 213\,$\pm$\,0 & 0.23\,$\pm$\,0.00 & 4.3\,$\pm$\,0.0 & 235\,$\pm$\,0 & 386 \\
\texttt{A\_vllm\_fp8\_nomtp} & 8K/512 & 4 & 3 & 547\,$\pm$\,1 & 0.71\,$\pm$\,0.00 & 6.0\,$\pm$\,0.0 & 164\,$\pm$\,0 & 178 \\
\texttt{A\_vllm\_fp8\_nomtp} & 8K/512 & 16 & 3 & 1,018\,$\pm$\,9 & 0.96\,$\pm$\,0.00 & 13.9\,$\pm$\,0.0 & 74\,$\pm$\,1 & 107 \\
\texttt{A\_vllm\_fp8\_nomtp} & 8K/512 & 64 & 3 & 1,446\,$\pm$\,5 & 0.98\,$\pm$\,0.00 & 42.1\,$\pm$\,0.3 & 27\,$\pm$\,0 & 76 \\
\texttt{A\_vllm\_fp8\_nomtp} & 32K/512 & 1 & 3 & 160\,$\pm$\,0 & 0.96\,$\pm$\,0.00 & 4.3\,$\pm$\,0.0 & 228\,$\pm$\,0 & 554 \\
\texttt{A\_vllm\_fp8\_nomtp} & 32K/512 & 4 & 3 & 301\,$\pm$\,1 & 1.75\,$\pm$\,0.01 & 9.8\,$\pm$\,0.3 & 103\,$\pm$\,0 & 342 \\
\texttt{A\_vllm\_fp8\_nomtp} & 32K/512 & 16 & 3 & 412\,$\pm$\,1 & 1.75\,$\pm$\,0.00 & 35.4\,$\pm$\,0.1 & 32\,$\pm$\,0 & 267 \\
\texttt{A\_vllm\_fp8\_nomtp} & 32K/512 & 64 & 3 & 468\,$\pm$\,0 & 1.78\,$\pm$\,0.00 & 132.5\,$\pm$\,0.3 & 11\,$\pm$\,0 & 236 \\
\texttt{A\_vllm\_fp8\_nomtp} & chat & 1 & 3 & 233\,$\pm$\,2 & 0.02\,$\pm$\,0.00 & 4.2\,$\pm$\,0.0 & 238\,$\pm$\,2 & 338 \\
\texttt{A\_vllm\_fp8\_nomtp} & chat & 4 & 3 & 667\,$\pm$\,30 & 0.04\,$\pm$\,0.00 & 5.7\,$\pm$\,0.0 & 176\,$\pm$\,2 & 134 \\
\texttt{A\_vllm\_fp8\_nomtp} & chat & 16 & 3 & 1,577\,$\pm$\,66 & 0.04\,$\pm$\,0.00 & 9.5\,$\pm$\,0.2 & 107\,$\pm$\,4 & 66 \\
\texttt{A\_vllm\_fp8\_nomtp} & chat & 64 & 3 & 3,293\,$\pm$\,52 & 0.07\,$\pm$\,0.00 & 17.3\,$\pm$\,0.1 & 59\,$\pm$\,1 & 33 \\
\texttt{A\_llamacpp\_q8\_mtp} & 32K/512 & 16 & 0 & \multicolumn{5}{l}{infeasible: exceeds the fixed KV pool (not run)} \\
\texttt{A\_llamacpp\_q8\_mtp} & 32K/512 & 64 & 0 & \multicolumn{5}{l}{infeasible: exceeds the fixed KV pool (not run)} \\
\texttt{A\_llamacpp\_q8\_mtp} & 8K/512 & 64 & 0 & \multicolumn{5}{l}{infeasible: exceeds the fixed KV pool (not run)} \\
\texttt{A\_llamacpp\_q8\_nomtp} & 32K/512 & 16 & 0 & \multicolumn{5}{l}{infeasible: exceeds the fixed KV pool (not run)} \\
\texttt{A\_llamacpp\_q8\_nomtp} & 32K/512 & 64 & 0 & \multicolumn{5}{l}{infeasible: exceeds the fixed KV pool (not run)} \\
\texttt{A\_llamacpp\_q8\_nomtp} & 8K/512 & 64 & 0 & \multicolumn{5}{l}{infeasible: exceeds the fixed KV pool (not run)} \\
\bottomrule
\end{longtable}
\end{footnotesize}

\section{Burst probes}
\label{app:probe}
Peak number of concurrently running requests reported by each engine's \texttt{/metrics} endpoint
when $K$ requests of $L$ prompt tokens and 64 output tokens are submitted at once. Because each request
generates only 64 tokens, it finishes soon after admission, so the probe measures how many long prompts are
admitted during a prefill burst rather than how many fit in memory. It reaches a memory or configured
limit for SGLang and TokenSpeed, but not for vLLM, which never ran more than \probeVllmThirtytwok{} 32K
requests at once although its own accounting allows \capConcMtp{} requests of \capMaxLen{} tokens. A probe
with long outputs, ramped until the engine queues, would be needed to measure capacity directly; we did not
run one.
\begin{center}\small\begin{tabular}{llrrr}
\toprule
Engine & KV dtype & $L$ (tokens) & submitted $K$ & peak running \\
\midrule
SGLang & BF16 & 8,192 & 512 & 48 \\
SGLang & BF16 & 32,768 & 160 & 38 \\
TokenSpeed & NVFP4 & 8,192 & 512 & 80 \\
TokenSpeed & NVFP4 & 32,768 & 160 & 80 \\
vLLM & NVFP4 & 8,192 & 512 & 41 \\
vLLM & NVFP4 & 32,768 & 160 & 12 \\
vLLM & BF16 & 32,768 & 160 & 12 \\
vLLM & FP8 & 32,768 & 160 & 12 \\
vLLM & BF16 & 131,072 & 48 & 3 \\
vLLM & BF16 & 262,144 & 24 & 2 \\
vLLM & FP8 & 131,072 & 48 & 3 \\
vLLM & FP8 & 262,144 & 24 & 2 \\
vLLM & NVFP4 & 131,072 & 48 & 3 \\
vLLM & NVFP4 & 262,144 & 24 & 2 \\
\bottomrule
\end{tabular}
\end{center}

\section{Reproducibility}
\label{app:repro}
\texttt{run\_all.py} executes \texttt{configs/matrix.yaml}. It can be restarted at any point and skips
runs that already succeeded. Every run appends one JSON record to \texttt{results/runs.jsonl}, with the
cell, server arguments, engine log, telemetry summary and per-request results. The file
\texttt{analysis/make\_figures.py} regenerates every figure and table, and every number macro in this paper,
from those records. \texttt{paper/check\_numbers.py} checks that the numbers in the text are all macros.
Model and dataset revisions, container digests and pip freezes are in \texttt{env/versions.json}.

\end{document}